%% file: main.tex
\documentclass[12pt,onecolumn]{IEEEtran}
\usepackage{graphicx}
\usepackage{amsmath,amssymb,amsthm,mathtools,booktabs}
\usepackage{physics}
\usepackage{placeins}
\usepackage{cite}
\usepackage[hidelinks]{hyperref}

\title{Perfect Quantum Encrypted Cloning:\\Share Dimension and Clifford Realizations}

\author{
Yingxian Hui and Yuwen Huang\thanks{Corresponding author: Yuwen Huang (yuwen.huang@ieee.org).}\\[2mm]
\small Data Science and Analytics Thrust\\
\small The Hong Kong University of Science and Technology (Guangzhou), Guangzhou, China\\
\small Email: yingxianhui1024@gmail.com; yuwen.huang@ieee.org}

\input{macros}

\begin{document}

\maketitle

\input{Abstract}

\input{1._Introduction}

\input{2._Preliminary_and_Notation}

\input{3._No-Go_Theorem_for_Qubit_Systems}

\input{4._A_Perfect_Qutrit_Construction}

\input{5._A_Stabilizer_Construction_on_Two-Qubit_Blocks}

\input{6._Simulations_and_Applications}

\input{7._Conclusion}

\clearpage
\appendices
\input{8._Appendix}

\input{Acknowledgement}

\clearpage

\bibliographystyle{IEEEtran}
\bibliography{references}

\end{document}

%% file: macros.tex
\theoremstyle{plain}
\newtheorem{theorem}{Theorem}[section]
\newtheorem{lemma}[theorem]{Lemma}
\newtheorem{proposition}[theorem]{Proposition}
\newtheorem{corollary}[theorem]{Corollary}
\theoremstyle{definition}
\newtheorem{definition}[theorem]{Definition}
\newtheorem{remark}[theorem]{Remark}

%% file: Abstract.tex
\begin{abstract}
For any positive integer $n$, quantum encrypted cloning maps an unknown quantum input state into $2n$ quantum subsystems, called shares, arranged as $n$ encrypted copies paired with $n$ key subsystems that together form a single-use decryption key, so that the unknown state can be recovered from any one copy with the key.
A subset of these $2n$ shares is called authorized if it contains at least one complete copy--key pair and at least one share from every other pair.
Ideally, every authorized subset recovers the input state exactly, whereas every other subset reveals no information about the input state.
For a single-qubit input state, the Yamaguchi--Kempf (YK) protocol [Phys.\ Rev.\ Lett., vol.~136, Art.~no.~010801, 2026] uses single-qubit subsystems and achieves exact recovery and zero information leakage when $n$ is even, whereas Gianini \emph{et al.} [arXiv:2604.10155, 2026] showed that certain unauthorized subsets leak partial information when $n$ is odd.
Whether single-qubit subsystems suffice for odd $n$ remains open.

In this paper, we prove that for every odd $n$, no protocol using single-qubit subsystems achieves exact recovery and zero information leakage for a single-qubit input state.
We then construct a three-level (qutrit) protocol that achieves both properties for every $n \geq 1$.
Together with the even-$n$ YK protocol, these results show that the minimum share dimension for a single-qubit input state is two for even $n$ and three for odd $n$.
For qubit-based hardware, we also construct a stabilizer-code protocol with two-qubit subsystems that achieves exact recovery and zero information leakage for any two-qubit input state (and hence any single-qubit input state) for every $n \geq 1$.
The circuits of this stabilizer-code protocol use only controlled-$X$ gates, with linear gate complexity and logarithmic depth.
In noisy simulations at $n = 50$ and two-qubit gate error rate $0.002$, our logarithmic-depth circuit attains entanglement fidelity $0.6016$ versus $0.4254$ for a two-copy YK baseline.
\end{abstract}

%% file: 1._Introduction.tex
\section{Introduction}
\label{sec:introduction}

\begin{figure*}[t]
\centering
\includegraphics[width=0.96\textwidth]{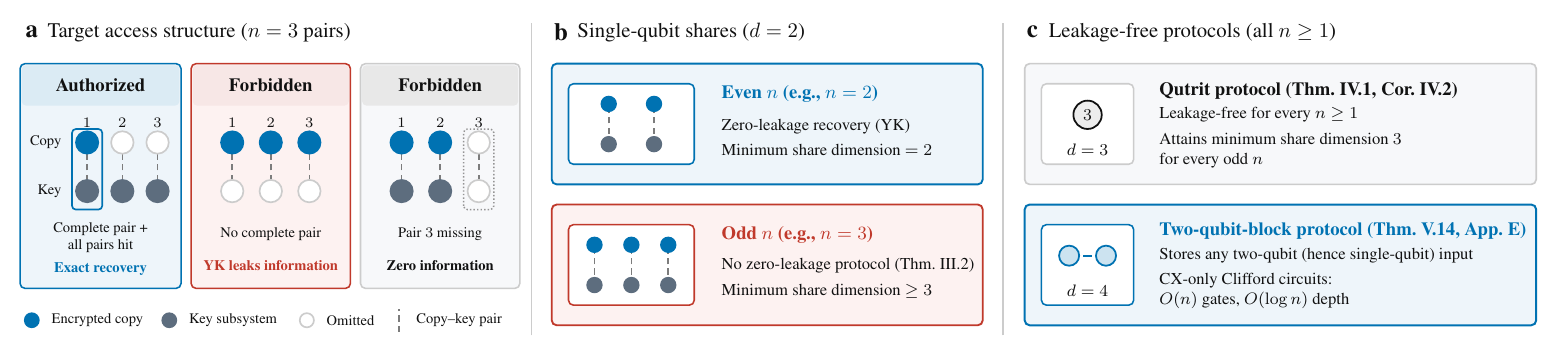}
\caption{Overview of our results: for $n = 3$ copy--key pairs, single-qubit protocols face an odd-$n$ parity impossibility, whereas our qutrit ($d = 3$) and two-qubit-block ($d = 4$) protocols achieve exact recovery with zero leakage for all $n \geq 1$.}
\label{fig:mechanism-overview}
\end{figure*}

Distributed quantum cloud storage and fault-tolerant backup must protect an unknown quantum input state against node loss and eavesdropping~\cite{cleve1999share,gottesman2000theory,ambainis2000private}, whereas the no-cloning theorem~\cite{wootters1982single} forbids copying it.
Quantum encrypted cloning~\cite{yamaguchi2026encrypted} addresses this need by mapping the input state into encrypted copies paired with key subsystems forming a single-use decryption key, enabling recovery from any one copy with the key, as demonstrated on superconducting quantum processors~\cite{yamaguchi2026experimental}.
A subset of these storage subsystems (called shares) is called \emph{authorized} if it contains at least one complete copy--key pair and at least one share from every other pair~\cite[Appendix~A]{yamaguchi2026encrypted}.
Ideally, every authorized subset recovers the input state exactly, whereas every other subset reveals no information about the input state (the \emph{target access structure}).
Figure~\ref{fig:mechanism-overview} summarizes our main results.

For a single-qubit input state and any positive integer $n$, the Yamaguchi--Kempf (YK) protocol~\cite{yamaguchi2026encrypted} uses $n$ copy--key pairs of single qubits, giving $2n$ single-qubit shares.
Gianini \emph{et al.}~\cite{gianini2026full,gianini2026encrypted} showed that in the YK protocol, every unauthorized subset of these $2n$ shares reveals no information about the input state when $n$ is even, whereas several unauthorized subsets leak partial information when $n$ is odd.
At $n = 3$, the three encrypted copies alone reveal the Pauli-$Y$ expectation value of the input state~\cite[Section~3.3]{gianini2026encrypted}.

One line of prior work studies encrypted cloning through quantum secret sharing~\cite{cleve1999share,gottesman2000theory}, which requires each share dimension to be at least the input-state dimension~\cite[Theorem~4]{gottesman2000theory} and yields constructions from secret-sharing schemes~\cite{lim2026encrypted,gianini2026access}.
In particular, Lim and Lo~\cite[Theorem~3]{lim2026encrypted} link $n = 2$ to a five-share threshold scheme, leaving general $n$ unaddressed.
In order to avoid single-qubit leakage, Cear\u{a}~\cite{ceara2026cloning} generalized the YK protocol to higher-dimensional shares, and Bai \emph{et al.}~\cite{bai2026classification} classified the resulting leakage.
However, for three-dimensional shares ($n \geq 2$), that generalization eliminates leakage only when $n \equiv 2 \pmod{3}$~\cite[Section~5]{gianini2026confidentiality}, leaving most odd $n$ unresolved.

In concurrent work, Calvi \emph{et al.}~\cite{calvi2026phase} modified the YK protocol to avoid leakage for $d$-dimensional shares ($n \geq 2$).
However, for odd $n$, their single-qubit impossibility result covers only a restricted family of protocols, and their four-dimensional protocols ($n \geq 3$) require non-Clifford gates.

Thus, for odd $n$, it remains open whether any completely positive trace-preserving (CPTP) protocol using only single-qubit shares avoids leakage for a single-qubit input state, and whether even-dimension leakage-free protocols require non-Clifford gates.
We resolve both questions for all CPTP protocols and every $n \geq 1$, establishing fundamental limits and Clifford-gate protocols.
Our main contributions are as follows.

\begin{enumerate}
\item \emph{Single-qubit parity classification.}
For odd $n \geq 1$, no CPTP protocol using only single-qubit shares achieves the target access structure for a single-qubit input state.
Together with the even-$n$ YK protocol, this yields an if-and-only-if parity classification for single-qubit shares.

\item \emph{Minimum common share dimension.}
We construct a three-dimensional (qutrit) protocol with an explicit unitary decoder for every minimal authorized subset that achieves the target access structure for every $n \geq 1$.
Restricting the input to a two-dimensional subspace shows that the minimum share dimension for a single-qubit input state is two for even $n$ and three for odd $n$.

\item \emph{Two-qubit-block stabilizer protocol.}
For qubit hardware, we construct a binary Calderbank--Shor--Steane (CSS) stabilizer-code protocol over $\mathbb{F}_4$ using only two-qubit shares that achieves the target access structure for any two-qubit (hence single-qubit) input state and every $n \geq 1$.
This protocol uses only controlled-$X$ (CX) gates with linear gate complexity and logarithmic depth, and is validated under qubit-level Qiskit noise up to $n = 50$ ($200$ storage qubits) against a two-copy YK baseline.
\end{enumerate}

The remainder of the paper is organized as follows.
Section~\ref{sec:preliminaries} introduces the channel model, target access structure, and reference-system criterion.
Section~\ref{sec:qubit-no-go} proves the parity impossibility for single-qubit shares at odd $n$.
Section~\ref{sec:qutrit-construction} presents the qutrit construction and determines the minimum common share dimension.
Section~\ref{sec:two-qubit-block-construction} presents the two-qubit-block stabilizer construction and linear-complexity CX circuits, and Section~\ref{sec:qiskit-validation} reports Qiskit validation and noise benchmarks.
Section~\ref{sec:conclusion} concludes the paper with open problems.
Supporting proofs, distance derivations, and logarithmic-depth pair-round circuits appear in Appendices~A--E.

\medskip\noindent\textit{Notation.}
For a positive integer $w$, we write $[w] \triangleq \{1,\ldots,w\}$.
We denote the imaginary unit by $\iota$, definitions by $\triangleq$, and matrix transpose by the superscript $\mathsf{T}$.
All logarithms are base two, and entropies are measured in bits.
We denote the fields of two and four elements by $\mathbb{F}_2$ and $\mathbb{F}_4$, respectively, the field trace from $\mathbb{F}_4$ to $\mathbb{F}_2$ by $\operatorname{tr}_{4/2}$, and the operator trace by $\operatorname{Tr}$.

%% file: 2._Preliminary_and_Notation.tex
\section{Framework and Notation}
\label{sec:preliminaries}

This section defines exact recovery and complete secrecy,
specifies the target access structure, defines the minimum common share dimension,
and introduces a reference-system criterion for checking
these properties.

\subsection{Quantum Channels and Access Structures}

All quantum systems considered here are finite-dimensional.
Standard definitions of quantum states, composite systems, and quantum channels follow~\cite{nielsen2010quantum}.
We write \(\mathcal H_A\) for the complex Hilbert space
of a system \(A\), \(\mathcal L(\mathcal H_A)\) for its
linear operators, and \(\mathcal D(\mathcal H_A)\) for
its density operators \(\rho_A\in\mathcal D(\mathcal H_A)\), satisfying \(\rho_A\geq0\)
and \(\operatorname{Tr}(\rho_A)=1\).

The input system is \(A\), and the output consists of \(w\) quantum
shares \(Q_1,\ldots,Q_w\). We write \(Q\) for the joint output system
\(Q_1\cdots Q_w\), with
\(\mathcal{H}_Q \triangleq \bigotimes_{j=1}^{w}\mathcal{H}_{Q_j}\).
An encoding channel is a CPTP linear map
\(
\mathcal E_{A\to Q}:
\mathcal L(\mathcal H_A)
\longrightarrow
\mathcal L(\mathcal H_Q).
\)
For $B\subseteq[w]$, we write $Q_B$ for the subsystem formed by
the shares indexed by $B$ and $\overline{B}$ for the complementary
index set $[w]\setminus B$.
We also use \(B\) to denote \(Q_B\) when the meaning is clear.

\begin{definition}[Authorized, forbidden, and intermediate subsystems]
The channel accessible to \(Q_B\) is
\(
\mathcal N_{Q_B}
\triangleq 
\operatorname{Tr}_{Q_{\overline B}}\circ\mathcal E_{A\to Q},
\)
where \(\operatorname{Tr}_{Q_{\overline B}}\) denotes the partial trace
over the complementary shares~\cite[Sec.~2.4.3]{nielsen2010quantum}.

The subsystem \(Q_B\) is authorized if every input state
can be recovered exactly. Equivalently, there exists a CPTP decoding
channel \(\mathcal D_{Q_B\to A}\) such that
\[
\mathcal D_{Q_B\to A}\circ\mathcal N_{Q_B}
=
\operatorname{id}_A,
\]
where \(\operatorname{id}_A\) is the identity channel on \(A\).

The subsystem \(Q_B\) is forbidden if its reduced state is independent of the input. Equivalently, there exists a fixed state
\(\tau_B\in\mathcal D(\mathcal H_{Q_B})\) such that
\[
\mathcal N_{Q_B}(\rho_A)=\tau_B
\qquad
\text{for every }\rho_A\in\mathcal D(\mathcal H_A).
\]

A subsystem is intermediate if it is neither authorized
nor forbidden.
\end{definition}
Throughout the paper, we use \emph{subset} for a set of shares and \emph{subsystem}
for the quantum system they form. A subset is called authorized,
forbidden, or intermediate when its corresponding subsystem
has that property.
We next specialize this general channel model to the paired share layout of encrypted cloning.

\subsection{The Encrypted-Cloning Storage Structure}

For $n\geq 1$, the storage register $\mathcal{R}_n\triangleq \{S_1,N_1,\ldots,S_n,N_n\}$
consists of $2n$ shares of a common dimension $q\geq 2$, grouped into
$n$ signal--noise pairs.
An encoding is any CPTP map from the input system $A$
to $\mathcal R_n$.
The recovery and secrecy requirements concern only
subsets of complete shares.
The Yamaguchi--Kempf protocol is an example with $q=2$.
Section~\ref{sec:qutrit-construction} uses \(q=3\), with each share consisting of a single qutrit, and Section~\ref{sec:two-qubit-block-construction} uses \(q=4\), with each two-qubit block constituting one share.

In the Yamaguchi--Kempf protocol, the input register $A$ contains the
input qubit, and each pair $(S_i,N_i)$ is initialized
in the Bell state
\[
\ket{\Phi^+}_{S_iN_i}
\triangleq 
\frac{1}{\sqrt2}
\left(\ket{00}+\ket{11}\right)_{S_iN_i},
\]
where each of the $2n$ qubits serves as one share.

The protocol applies the encryption unitary
\cite{yamaguchi2026encrypted}
\[
U_{\mathrm{enc}}^{(n)}
\triangleq
e^{-\iota\pi X^{\otimes(n+1)}/4}
e^{-\iota\pi Z^{\otimes(n+1)}/4}
\]
to $A,S_1,\ldots,S_n$, where $X$ and $Z$ are
the usual qubit Pauli operators.
It acts as the identity on $N_1,\ldots,N_n$.
After encoding, the output register $A$ is discarded,
leaving the storage register $\mathcal R_n$.
The resulting storage channel is
\[
\mathcal E_{A\to\mathcal R_n}(\rho_A)
\triangleq
\operatorname{Tr}_A
\left[
U_{\mathrm{enc}}^{(n)}
\left(
\rho_A\otimes
\bigotimes_{j=1}^{n}
\ket{\Phi^+}\!\bra{\Phi^+}_{S_jN_j}
\right)
U_{\mathrm{enc}}^{(n)\dagger}
\right].
\]

We express the recovery and secrecy requirements in terms of how many shares a subset contains from each pair.

\begin{definition}[Occupancy profile]
For a subset \(B\subseteq\mathcal R_n\), its occupancy
profile is
\[
\lambda(B)
\triangleq 
\bigl(\lambda_1(B),\ldots,\lambda_n(B)\bigr),
\qquad
\lambda_i(B)
\triangleq 
\left|B\cap\{S_i,N_i\}\right|.
\]
Each entry belongs to \(\{0,1,2\}\) and records the number
of shares from the \(i\)-th signal--noise pair contained
in \(B\).
\end{definition}

\begin{definition}[Target access structure]
\label{def:target-structure}
An encoding realizes the target access structure
if every subset containing at least one share from
each pair and both shares from at least one pair is
authorized, while every other subset is forbidden.
Equivalently, the authorized occupancy profiles have
no zero entry and at least one entry equal to \(2\).
\end{definition}

Under this target access structure, the minimal
authorized subsets have profile \((2,1,\ldots,1)\),
up to a permutation of the entries. Removing any share
from such a subset produces a forbidden subset.
The forbidden subsets either miss an entire pair
or contain exactly one share from each pair.
Up to a permutation of the pairs, subsets of the
latter type can be written as
\[
B_{n,p}
\triangleq 
\{S_1,\ldots,S_p,N_{p+1},\ldots,N_n\},
\qquad p\in\{0,\ldots,n\}.
\]

\begin{definition}[Minimum common share dimension]
For a single-qubit input state and \(n\geq1\) signal--noise pairs, we define the minimum common share dimension as
\[
q_{\min}(n)\triangleq
\min\{q\in\mathbb Z_{\geq2}\mid
\text{a valid CPTP encoding exists}\},
\]
where an encoding is valid if it realizes the target access structure of Definition~\ref{def:target-structure}.
\end{definition}

We next characterize these recovery and secrecy conditions using a single entangled reference state.

\subsection{Reference-System Criterion for Access Structures}

A single reference--output state suffices to test exact recovery and
complete secrecy for every input state. We obtain this state by
encoding one half of a maximally entangled state, as in quantum
secret sharing~\cite[Sec.~3]{imai2005quantum}.
We set $q_A\triangleq\dim\mathcal{H}_A\geq 2$ and introduce a reference
system $R$ with $\mathcal{H}_R\cong\mathcal{H}_A$.
The reference is used only for the analysis and is not
one of the stored shares.
We define the maximally entangled state
\[
\ket{\Phi_{q_A}}_{RA}
\triangleq 
\frac{1}{\sqrt {q_A}}
\sum_{j=0}^{q_{A}-1}\ket{j}_R\ket{j}_A.
\]

\begin{definition}[Normalized Choi state]
For an encoding channel \(\mathcal E_{A\to Q}\), its
normalized Choi state is
\[
\Omega_{RQ}
\triangleq 
(\operatorname{id}_R\otimes\mathcal E_{A\to Q})
\left(\ket{\Phi_{q_A}}\!\bra{\Phi_{q_A}}_{RA}\right),
\]
using the normalized version of the Choi operator
defined in~\cite[Def.~4.4.4]{wilde2017quantum}.
\end{definition}

The reduced state of $R$ remains maximally mixed after encoding,
with $\Omega_R = I_R/q_A$.
For any subsystem $B$ of $Q$ with complement $\overline{B}$, we write
\[
\Omega_{RB}\triangleq \operatorname{Tr}_{\overline{B}}(\Omega_{RQ}),
\qquad
\Omega_B
\triangleq 
\operatorname{Tr}_R(\Omega_{RB}).
\]
The quantum mutual information between $R$ and $B$ is
\[
I(R:B)_\Omega
\triangleq
S(\Omega_R)+S(\Omega_B)-S(\Omega_{RB}),
\]
where \(S(\rho)\triangleq-\operatorname{Tr}\bigl(\rho\log_2(\rho)\bigr)\) is the
von Neumann entropy measured in bits.

For a subsystem $X$, we write $S(X)_\Omega\triangleq S(\Omega_X)$,
where $\Omega_X$ is the reduced state on $X$.
For disjoint subsystems $X$ and $Y$, the conditional entropy is
$S(X\mid Y)_\Omega\triangleq S(XY)_\Omega-S(Y)_\Omega$.
For disjoint subsystems $X$, $Y$, and $Z$, the conditional mutual information is
\[
I(X:Y\mid Z)_\Omega
\triangleq S(XZ)_\Omega+S(YZ)_\Omega-S(Z)_\Omega-S(XYZ)_\Omega.
\]
Both quantities are used in the proof of Lemma~\ref{lem:qss-parity}.
The following criterion characterizes
access to the input using this single state.

\begin{lemma}[Reference-system criterion~{\cite[Lemma~1]{sarvepalli2011bounds}}]
\label{lem:reference-criterion}
For any quantum channel $\mathcal E_{A\to Q}$ and any
subsystem $B$ of its output $Q$, the following statements hold.
\begin{enumerate}
\item
The subsystem \(B\) is forbidden if and only if
\[
\Omega_{RB}=\frac{I_R}{q_A}\otimes\Omega_B,
\]
or equivalently, the mutual information \(I(R:B)_\Omega=0\).

\item
The subsystem \(B\) is authorized if and only if
\[
I(R:B)_\Omega=2\log_2(q_A).
\]

\item
The subsystem \(B\) is intermediate if and only if
\[
0<I(R:B)_\Omega<2\log_2(q_A).
\]
\end{enumerate}
\end{lemma}

\begin{proof}
The Choi correspondence identifies a constant channel to $B$
with $\Omega_{RB}=(I_R/q_A)\otimes\Omega_B$,
which is equivalent to $I(R:B)_\Omega=0$.

In order to characterize exact recovery, we use a Stinespring dilation of the
channel from $A$ to $B$ and denote its complementary output by $F$.
The resulting state $\Omega_{RBF}$ is pure, which implies
$I(R:B)_\Omega+I(R:F)_\Omega=2\log_2(q_A)$.
Consequently, the condition $I(R:B)_\Omega=2\log_2(q_A)$ is equivalent to decoupling
$R$ from $F$, and hence to exact recovery from $B$
by Uhlmann's theorem and the Choi correspondence.

The intermediate case follows from these two characterizations
and the bound $0\le I(R:B)_\Omega\le 2\log_2(q_A)$.
\end{proof}

The reference-system criterion expresses exact recovery
and complete secrecy as mutual-information conditions.
In Section~\ref{sec:qubit-no-go}, we use these conditions to determine when
the target access structure can be realized with a qubit
input and single-qubit shares.

%% file: 3._No-Go_Theorem_for_Qubit_Systems.tex
\section{Parity Classification for Single-Qubit Shares}
\label{sec:qubit-no-go}

This section recalls the even-$n$ single-qubit construction and proves that no CPTP encoding into single-qubit shares realizes the target access structure when $n$ is odd.

\subsection{The Even-\texorpdfstring{$n$}{n} Case}

For even $n$, the Yamaguchi--Kempf construction realizes the target access structure with single-qubit shares.
Every subset of storage shares whose occupancy profile contains a zero or equals $(1,\ldots,1)$ is forbidden~\cite[Proposition~2]{gianini2026encrypted}.
Exact recovery is required from any subset $B\subseteq\mathcal{R}_n$ containing at least one share from each pair and both shares from at least one pair.
For any such $B$, the storage complement $\overline{B}=\mathcal{R}_n\setminus B$ contains no complete pair and satisfies $|\overline{B}|<n$.
Including the discarded output qubit $A$ gives the full complementary subsystem $\{A\}\cup\overline{B}$, which is forbidden~\cite[Section~3.2]{gianini2026full}.
Because the full encoding is isometric, recovery--secrecy complementarity guarantees exact recovery from $B$.
When $n$ is odd, however, this single-qubit protocol leaks partial information, raising the question of whether any other single-qubit encoding can eliminate the leak.

\subsection{No-Go Theorem for Odd \texorpdfstring{$n$}{n}}
We first recall a leakage example, then state a general
parity lemma and apply it to prove the no-go theorem
for odd $n$.
For $n=3$, the subset $\{S_1,S_2,S_3\}$ has occupancy
profile $(1,1,1)$ and is therefore required to be forbidden
under the target access structure.
Under the Yamaguchi--Kempf encoding, however, Gianini \emph{et al.}~\cite{gianini2026encrypted} show that this subset reveals the Pauli-$Y$ expectation value $\operatorname{Tr}(\rho_A Y)$ of the input state $\rho_A$.
In order to obtain a restriction on arbitrary CPTP encodings of
a qubit into single-qubit shares, we use the minimal
authorized subsets of the target access structure.
Each such subset contains $n+1$ shares and becomes
forbidden when any one share is removed.
The following lemma shows that such a subset contains
an odd number of qubit shares.

\begin{lemma}[Parity obstruction for quantum secret sharing]
\label{lem:qss-parity}
For any CPTP channel $\mathcal{E}_{A\to Q_1\cdots Q_w}$ encoding a single-qubit input system $A$ into $w\ge 1$ single-qubit shares, if $Q_1\cdots Q_w$ is authorized whereas $Q_1\cdots Q_{j-1}Q_{j+1}\cdots Q_w$ is forbidden for every $j\in[w]$, then $w$ is odd.
Conversely, for every odd $w\ge1$, there exists a CPTP
encoding satisfying these conditions.
\end{lemma}
For the necessity direction, we proceed in four steps.
\begin{enumerate}
\item
For a maximally mixed input, the entropy chain forces
every share to be maximally mixed and independent
of all the remaining shares.

\item
Exact recovery then makes the encoding a unitary
acting on the input together with a maximally mixed
ancilla of $w-1$ qubits.

\item
Secrecy of every subset of $w-1$ shares forces every
Pauli string appearing in the expansion of each encoded
Pauli operator $L_X$, $L_Y$, or $L_Z$ to act
nontrivially on all $w$ shares.

\item
The complex-linear spin-flip map multiplies each of
these operators by $(-1)^w$ but reverses products.
Therefore, the equation $L_XL_Y=\iota L_Z$ forces $(-1)^w=-1$,
and hence $w$ is odd.
\end{enumerate}
The full proof, including the converse, is given
in Appendix~\ref{app:parity-obstruction}.

Qubit-share $(w,w)$ quantum secret-sharing schemes were
constructed by Ouyang et al.~\cite{ouyang2017computing}
for $w\equiv 1\pmod 4$ and by Bai et al.~\cite{bai2018quantum}
for odd $w$.
The necessity direction of Lemma~\ref{lem:qss-parity} establishes the
corresponding parity restriction for arbitrary CPTP
encodings into single-qubit shares.

\begin{theorem}[No-go theorem for odd $n$]
\label{thm:odd-n-no-go}
For every odd integer $n\geq 1$, there exists no CPTP encoding channel
\[
\mathcal{E}_{A\rightarrow\mathcal{R}_{n}}
:
\mathcal{D}(\mathbb{C}^{2})
\longrightarrow
\mathcal{D}\!\left((\mathbb{C}^{2})^{\otimes 2n}\right)
\]
that realizes the target access structure of Definition~\ref{def:target-structure}.
\end{theorem}

\begin{proof}
If such an encoding existed for an odd integer $n\geq 1$, we would examine the subset $M\triangleq \{S_1,N_1,S_2,\ldots,S_n\}$.
Because $M$ has occupancy profile \((2,1,\ldots,1)\), it is
authorized and contains \(w=n+1\) qubit shares.

Removing $S_1$ or $N_1$ leaves exactly one qubit from each pair,
while removing $S_j$ for $j\geq 2$ leaves no qubit from the $j$-th pair.
In either case, the remaining subset is forbidden.

The channel accessible to \(M\) satisfies the assumptions
of Lemma~\ref{lem:qss-parity}, which implies \(w=n+1\) is
odd. This contradicts the assumption that \(n\) is odd.
\end{proof}

\begin{corollary}[Parity classification]
\label{cor:qubit-parity-classification}
For any integer $n\ge1$, there exists a CPTP encoding of a qubit into
$2n$ single-qubit shares that realizes the target access structure
if and only if $n$ is even.
\end{corollary}

\begin{proof}
The even-$n$ case is realized by the Yamaguchi--Kempf construction.
The odd-$n$ case is excluded by the preceding no-go theorem.
\end{proof}

\begin{remark}
The proof requires only that
$M=\{S_1,N_1,S_2,\ldots,S_n\}$ be authorized and that
$M\setminus\{Q\}$ be forbidden for every $Q\in M$.
Because $|M|=n+1$, there are $n+1$ such forbidden subsets,
each containing $n$ qubits.
For odd $n$, these $n+2$ requirements (one exact-recovery requirement for $M$ and $n+1$ secrecy requirements) alone are incompatible
with a CPTP encoding into single-qubit shares. This impossibility is independent of the rest of the access structure.
The application of Lemma~\ref{lem:qss-parity} requires every share in $M$ to be a qubit, including the noise share $N_1$.
\end{remark}

The smallest case is $n=1$.
Under the target access structure, the shares $S_1$ and $N_1$
jointly allow exact recovery of the input qubit, while each share
alone is forbidden.
Lemma~\ref{lem:qss-parity} with $w=2$ precludes this behavior when both
shares are single qubits.

For a qubit input, Corollary~\ref{cor:qubit-parity-classification} establishes that \(q_{\min}(n)=2\) for even \(n\) and \(q_{\min}(n)\geq3\) for odd \(n\). It remains to determine whether qutrit shares suffice for every odd \(n\).

In the next section, we present a quadratic-phase qutrit construction for every \(n\geq1\) and compare it with concurrent work~\cite{calvi2026phase}. We then combine this construction with Corollary~\ref{cor:qubit-parity-classification} to determine \(q_{\min}(n)\).

%% file: 4._A_Perfect_Qutrit_Construction.tex
\section{A Qutrit Construction and Minimum Share Dimension}
\label{sec:qutrit-construction}

This section gives a qutrit encoding that realizes the target
access structure for every $n\ge1$, with an explicit unitary
decoder for each minimal authorized subset.
Cear\u{a}~\cite{ceara2026cloning} provides encryption and
decryption operators in arbitrary dimensions, but does not
establish all the secrecy conditions required here.
Bai et al.~\cite{bai2026classification} identify leakage in
subsets containing one share from each pair for that encoding.
Our quadratic phase choice makes these subsets forbidden.
In concurrent work, Calvi et~al.~\cite{calvi2026phase} obtain the same
$d=3$ quadratic phase table as a special case of an odd-dimensional
mixed-quadratic family for $n\geq 2$.
Here we give a self-contained proof covering all $n\geq 1$ and arbitrary
minimal authorized subsets in order to establish the exact minimum common
share dimension for a qubit input.

In this section and Appendix~\ref{app:qutrit-proof}, the qutrit Weyl operators
are $W_{ab}\triangleq X^a Z^b$ for $a,b\in\mathbb Z_3$.
With $\zeta\triangleq  e^{2\pi\iota/3}$, the operators
$X$ and $Z$ act on the computational basis as
\[
X\ket{x}\triangleq\ket{x+1},\qquad
Z\ket{x}\triangleq\zeta^x\ket{x},\qquad x\in\mathbb Z_3.
\]
All arithmetic on basis labels and phase exponents
is modulo three.

We fix \(n\geq 1\). The input register \(A\) holds an arbitrary
qutrit state. We initialize each signal--noise pair \((S_i,N_i)\)
in the maximally entangled state
\[
\ket{\Phi_3}_{S_iN_i}
\triangleq 
\frac{1}{\sqrt 3}
\sum_{x=0}^{2}
\ket{x}_{S_i}\ket{x}_{N_i}.
\]
We set \(m\triangleq  n+1\) and choose
\[
\gamma_{ab}
\triangleq 
\zeta^{a^2+b^2-mab}.
\]
Accordingly, we define the encryption operator on \(A,S_1,\ldots,S_n\)
by
\[
U_{\mathrm{enc, 3}}^{(n)}
\triangleq 
\frac{1}{3}
\sum_{a,b\in\mathbb Z_3}
\gamma_{ab}W_{ab}^{\otimes m}.
\]
This operator acts as the identity on the noise
registers \(N_1,\ldots,N_n\).
After applying it to the input and the initialized
pairs, we discard the output register \(A\).
The remaining registers in $\mathcal R_n$ store the encoded information.

The quadratic phase $\gamma_{ab}$ ensures that the reduced
state on each $B_{n,p}$ is independent of the input.
By character orthogonality, a Weyl term can contribute to
this state only if its label solves a homogeneous
$2\times 2$ linear system over $\mathbb Z_3$.
Its determinant is $1+(m+p)^2$, which is nonzero because
every square in $\mathbb Z_3$ is either $0$ or $1$.
Thus only the identity term survives, and the reduced
state is maximally mixed.

\begin{theorem}[Qutrit access structure]
\label{thm:qutrit-construction}
For every $n\geq 1$, the operator $U_{\mathrm{enc, 3}}^{(n)}$
is unitary, and the resulting storage encoding realizes
the target access structure of Definition~\ref{def:target-structure}
for an arbitrary qutrit input.
Every subset $B\subseteq\mathcal R_n$ whose occupancy profile
contains no zero and at least one entry equal to $2$ is authorized,
whereas every other subset, including each $B_{n,p}$
with $0\le p\le n$, is forbidden.
An explicit unitary decoder for each minimal authorized
subset is given in Appendix~\ref{app:qutrit-recovery}.
\end{theorem}

\begin{proof}
We summarize the overlap and differences relative to concurrent work by Calvi et~al.~\cite[Theorem~5 and Proposition~A1]{calvi2026phase}, and give the complete algebraic proof in Appendix~\ref{app:qutrit-proof}.
For $n \geq 2$, our phase exponent satisfies $a^2 + b^2 - mab \equiv a^2 + b^2 + 2^{-1}(n+1)ab \pmod{3}$, secrecy on $B_{n,p}$ reduces to the same modulo-three determinant $1 + (m+p)^2 \not\equiv 0$, and the decoder on the all-key subset $B_1 = \{S_1,N_1,\ldots,N_n\}$ matches their Proposition~A1 decoder.
Our result differs in three respects.
First, our proof covers $n = 1$ with $m = 2$, which lies outside the standing requirement $n \geq 2$ of~\cite{calvi2026phase}.
Second, on mixed minimal authorized subsets containing at least one singleton signal share outside the complete pair, reference~\cite{calvi2026phase} establishes recovery nonconstructively via pure-state complementarity, whereas Appendix~\ref{app:qutrit-recovery} provides one closed-form unitary decoder for all $n \cdot 2^{n-1}$ minimal authorized subsets.
Third, restricting the input to a two-dimensional subspace and applying a trace-preserving projection after decoding yields a qubit-input scheme that closes the minimum common share dimension over all CPTP encodings.
\end{proof}

\begin{corollary}[Minimum common share dimension]
\label{cor:minimum-share-dimension}
For a qubit input and every integer $n\geq1$, the
minimum common share dimension is
\[
q_{\min}(n)=
\begin{cases}
2, & n \text{ even},\\
3, & n \text{ odd}.
\end{cases}
\]
\end{corollary}

\begin{proof}
For even \(n\), the Yamaguchi--Kempf protocol realizes the target access structure with single-qubit shares, giving \(q_{\min}(n)=2\). For odd \(n\), Theorem~\ref{thm:odd-n-no-go} implies that \(q_{\min}(n)\geq3\). Restricting the input of Theorem~\ref{thm:qutrit-construction} to \(\operatorname{span}\{\ket{0},\ket{1}\}\subset\mathbb{C}^3\) and applying a CPTP projection after decoding that maps \(\ket{2}\bra{2}\) onto \(\ket{0}\bra{0}\) preserves exact recovery onto \(\mathbb{C}^2\) and complete secrecy. Hence \(q_{\min}(n)\leq3\), establishing equality for odd \(n\).
\end{proof}

Embedding each qutrit share in a two-qubit block leaves
the input dimension at three, below Gottesman's upper
bound of four~\cite[Theorem~4]{gottesman2000theory}.
In the next section, we construct a binary CSS code
over $\mathbb{F}_4$ that attains this bound for every
$n\geq1$.

%% file: 5._A_Stabilizer_Construction_on_Two-Qubit_Blocks.tex
\section{A Stabilizer Construction on Two-Qubit Blocks}
\label{sec:two-qubit-block-construction}

This section constructs a binary stabilizer encoding that stores an arbitrary two-qubit input state and realizes the target access structure for every $n\geq 1$.
Each storage share consists of two physical qubits accessed as a single block, and each signal--noise pair contains two such blocks.
Both the input and each share have dimension four.
The ratio of share dimension to input dimension therefore remains one, as in the Yamaguchi--Kempf construction.
The required finite-field and stabilizer preliminaries are collected in Appendix~\ref{app:f4-stabilizer-preliminaries}.
We begin with an $n=3$ example and a comparison with two independent Yamaguchi--Kempf encodings.
We then define the encoder over $\mathbb{F}_4$, derive the code's stabilizer and logical operators, establish the access structure, and give an explicit decoding circuit.

\begin{figure}[tbp]
\centering
\includegraphics[width=\linewidth]
{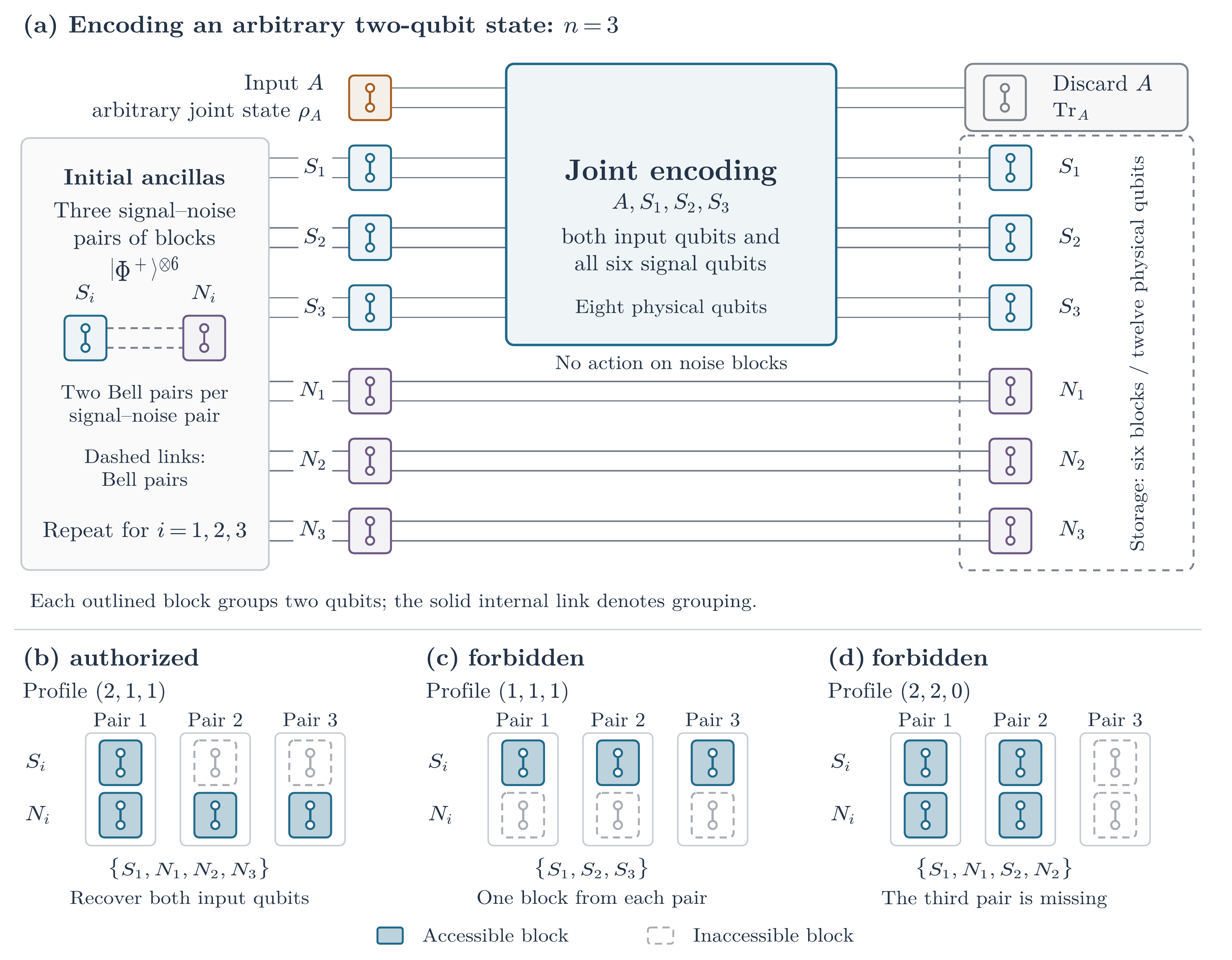}
\caption{Two-qubit-block encoding for $n=3$ showing an authorized subset in (b) and forbidden subsets in (c) and (d).}
\label{fig:two-qubit-block-overview}
\end{figure}

\noindent\textit{Example: three signal--noise pairs.}
Figure~\ref{fig:two-qubit-block-overview} illustrates the
construction for \(n=3\), which stores a two-qubit input
in six two-qubit blocks. Specifically, the three noise blocks
\(N_1,N_2,N_3\) serve as a common quantum key and,
together with any one signal block \(S_i\), permit
exact recovery of the entire input. In contrast, the subsets $\{N_1,N_2,N_3\}$ and $\{S_1,S_2,S_3\}$ are both forbidden. Moreover, the subset $\{S_1,N_1,S_2,N_2\}$ is also
forbidden, despite containing as many blocks as the authorized
subset $\{S_1,N_1,N_2,N_3\}$, because it misses the third pair.
These properties follow from the upcoming
Theorem~\ref{thm:f4-perfect-construction}.

\noindent\textit{Comparison with two independent
Yamaguchi--Kempf encodings.}
For comparison, we encode each input qubit separately using
the Yamaguchi--Kempf protocol with three signal--noise
pairs, and group corresponding output qubits into
two-qubit blocks. This gives the same six storage blocks
and twelve physical storage qubits as our construction.
For a single input qubit, the three-signal subsystem
retains its \(Y\) component~\cite{gianini2026encrypted}.
Consequently, for an arbitrary joint two-qubit input state
\(\rho_A\), the three signal blocks retain the coefficients
corresponding to \(Y\otimes I\), \(I\otimes Y\), and
\(Y\otimes Y\) in its Pauli expansion.
\[
\operatorname{Tr}\!\left[\rho_A(Y\otimes I)\right],
\qquad
\operatorname{Tr}\!\left[\rho_A(I\otimes Y)\right],
\qquad
\operatorname{Tr}\!\left[\rho_A(Y\otimes Y)\right].
\]
Thus, grouping the two independently encoded outputs
into blocks does not eliminate leakage, whereas the
same subset \(\{S_1,S_2,S_3\}\) is forbidden in our construction.

\subsection{Encoding Construction}

Each storage share is a two-qubit block, which we represent
as one four-dimensional register called a ququart. We label its computational basis
by the elements of
\[
\mathbb F_4
=
\left\{
x_1+x_2\omega:
x_1,x_2\in\mathbb F_2
\right\},
\qquad
\omega^2+\omega+1=0.
\]
In this section and Appendices~\ref{app:f4-stabilizer-preliminaries} and~\ref{app:proofs-of-the-structural-lemmas}, we use $X(a)$, $Z(b)$,
and $W(a,b)$ to denote the $\mathbb{F}_4$ Pauli operators
on ququart registers.
For $a,b,x\in\mathbb{F}_4$, we define
\[
X(a)\ket{x}\triangleq \ket{x+a},\qquad
Z(b)\ket{x}
\triangleq 
(-1)^{\operatorname{tr}_{4/2}(bx)}\ket{x},
\qquad
W(a,b)\triangleq X(a)Z(b),
\]
where $\operatorname{tr}_{4/2}(z)\triangleq z+z^2$ is the
absolute trace from $\mathbb F_4$ to $\mathbb F_2$.
The local identification
\[
J\ket{x_1+x_2\omega}
\triangleq
\ket{x_1}\ket{x_2},
\qquad
x_1,x_2\in\mathbb F_2,
\]
represents each ququart as two qubits. Under this
identification, the \(\mathbb F_4\) Pauli operators become
ordinary two-qubit Pauli operators.

We fix $n\geq 1$. The ququart register $A$ holds an arbitrary
two-qubit input state. For each $i\in[n]$, we initialize the signal
register $S_i$ and the noise register $N_i$ in the maximally
entangled state
\[
\ket{\Phi_4}_{S_iN_i}
\triangleq 
\frac{1}{2}
\sum_{x\in\mathbb F_4}
\ket{x}_{S_i}\ket{x}_{N_i}.
\]

The encoding acts on \(A, S_1,\ldots, S_n\) and leaves the
noise registers unchanged. In order to specify its action on
computational-basis labels, we set \(m\triangleq  n+1\) and
define
\(
\mathbf 1_m
\triangleq 
(1,\ldots,1)^{\mathsf T}
\in\mathbb F_4^m,\ 
\Xi_m
\triangleq 
\mathbf 1_m\mathbf 1_m^{\mathsf T},
\)
and
\(
M_n\triangleq  I_m+\omega \Xi_m.
\)
Here, the component \(\Xi_m\) is the \(m\times m\) all-ones matrix.
All matrix arithmetic is over \(\mathbb F_4\), which
has characteristic two.

\begin{definition}[Encoding map]
\label{def:encoding-map}
We define the action of $U_{M_n}$ on the computational basis of
$AS_1\cdots S_n$ by
\[
U_{M_n}\ket{\mathbf x}
\triangleq 
\ket{M_n\mathbf x},
\qquad
\mathbf x\in\mathbb F_4^m.
\]
On a computational-basis state, the unitary $U_{M_n}$ adds $\omega T$
to each of the $n+1$ register labels, where $T$ is the sum
of their original values in $\mathbb{F}_4$.

The encoding map
\(
V_n:
\mathcal H_A
\longrightarrow
\mathcal H_{AS_1N_1\cdots S_nN_n}
\)
is defined by
\[
V_n\ket{\psi}_A
\triangleq 
\left(
U_{M_n}\otimes I_{N_1\cdots N_n}
\right)
\left(
\ket{\psi}_A\otimes
\bigotimes_{i=1}^{n}\ket{\Phi_4}_{S_iN_i}
\right).
\]
\end{definition}
\begin{remark}[Weyl-sum representation]
For $a,b,x\in\mathbb F_4$, the Weyl operators
$W(a,b)=X(a)Z(b)$ act as
\[
W(a,b)\ket{x}
=
(-1)^{\operatorname{tr}_{4/2}(bx)}\ket{x+a}.
\]
The encoding unitary admits the expansion
\[
U_{M_n}
=
\frac{1}{4}
\sum_{a,b\in\mathbb F_4}
(-1)^{\operatorname{tr}_{4/2}(\omega^{-1}ab)}
W(a,b)^{\otimes(n+1)}.
\]
Here $\omega^{-1}=\omega^2$, and the coefficients
are independent of $n$. The coefficients are obtained by taking the Hilbert--Schmidt
inner products of $U_{M_n}$ with $W(a,b)^{\otimes(n+1)}$.
In contrast to the non-Clifford $\mathbb{Z}_4$ phase tables of~\cite{calvi2026phase} for $d=4$ and odd $n\geq 3$, this single $n$-independent $\pm 1$ phase table over $\mathbb{F}_4$ yields a Clifford encoding for every odd and even $n\geq 1$.
\end{remark}

The operator $U_{M_n}$ is unitary, and $V_n$ is an isometry.
These properties follow from the invertibility of $M_n$,
which is proved in the upcoming Lemma~\ref{lem:f4-matrix-clifford}.
The matrix $M_n$ acts on finite-field labels, while
$U_{M_n}$ acts on the corresponding computational-basis states.

For $s\in\mathbb F_4$ and
$\mathbf{x}=(x_1,\ldots,x_n)^\mathsf T\in\mathbb F_4^n$,
we write $\binom{s}{\mathbf{x}}$ for the column vector $(s,x_1,\ldots,x_n)^\mathsf T$.
For an input basis state $\ket{s}$, the encoded state is
\[
\ket{s_L}
\triangleq 
V_n\ket{s}
=
\frac{1}{2^n}
\sum_{\mathbf x\in\mathbb F_4^n}
\left|
M_n
\binom{s}{\mathbf x}
\right\rangle_{AS_1\cdots S_n}
\otimes
\ket{\mathbf x}_{N_1\cdots N_n},
\qquad
s\in\mathbb F_4.
\]

\begin{definition}[Code space and storage channel]
The code space of the full encoding is
\[
\mathcal C_n
\triangleq 
V_n(\mathcal H_A)
=
\operatorname{span}
\left\{
\ket{s_L}:s\in\mathbb F_4
\right\}.
\]
After encoding, the output register \(A\) is discarded.
The resulting storage channel is
\[
\mathcal E_{A\to\mathcal R_n}(\rho_A)
\triangleq  \operatorname{Tr}_A\!\left(V_n\rho_A V_n^\dagger\right),
\]
with storage register $\mathcal R_n$ as defined in Section~\ref{sec:preliminaries}.
\end{definition}

The code space \(\mathcal C_n\) occupies \(2n+1\)
ququart registers, whereas the storage channel \(\mathcal E_{A\to\mathcal R_n}\) stores the
input in \(2n\) ququart shares. Under \(J\), these
correspond to \(2n+1\) and \(2n\) two-qubit blocks,
respectively.

\begin{remark}[CSS structure]
We order the coordinates as
$A,S_1,\ldots,S_n,N_1,\ldots,N_n$ and define the
classical linear codes
\[
\begin{aligned}
C_1
&\triangleq
\left\{
\begin{pmatrix}
M_n\binom{s}{\mathbf x}\\
\mathbf x
\end{pmatrix}
:
s\in\mathbb F_4,\;
\mathbf x\in\mathbb F_4^n
\right\},\\
C_2
&\triangleq
\left\{
\begin{pmatrix}
M_n\binom{0}{\mathbf x}\\
\mathbf x
\end{pmatrix}
:
\mathbf x\in\mathbb F_4^n
\right\}.
\end{aligned}
\]
The upper block contains the $n+1$ basis labels of
$A,S_1,\ldots,S_n$, while the lower block contains
the $n$ basis labels of $N_1,\ldots,N_n$, which are
unchanged by the encoding unitary.
Both classical codes have length $2n+1$. Setting $s=0$ in the
definition of $C_1$ gives the subcode $C_2$. Their dimensions are
$\dim_{\mathbb{F}_4} C_1=n+1$ and $\dim_{\mathbb{F}_4} C_2=n$.
For each $s\in\mathbb F_4$, the encoded state
$|s_L\rangle$ is the normalized uniform superposition
over the coset
\[
\begin{pmatrix}
M_n\binom{s}{0}\\
0
\end{pmatrix}
+C_2,
\]
where each vector $0$ has length $n$.
These are precisely the four cosets of $C_2$ in $C_1$.
Thus $\mathcal C_n$ is a CSS stabilizer code~\cite{calderbank1998quantum,ketkar2006nonbinary} associated with the nested pair $C_2\subseteq C_1$~\cite[Sec.~4]{grassl2003efficient}.
\end{remark}

The finite-field linear transformations used in CSS encoders
can be implemented using addition and multiplication
gates~\cite[Sec.~4]{grassl2003efficient}.
For the matrix $M_n$, the difference \(M_n-I_m=\omega\Xi_m\) has rank one. This gives the following linear-complexity encoding circuit.

\begin{theorem}[Linear-complexity encoding circuit]
\label{thm:linear-size-encoding}
For every $n\geq 1$, the unitary $U_{M_n}$ admits an implementation
on $A,S_1,\ldots,S_n$ using $6n+4$ CX gates and no additional ancillas.
Including preparation of the $n$ signal--noise Bell pairs,
the encoding isometry $V_n$ can be implemented using
$8n+4$ CX gates and $2n$ Hadamard gates.
These counts require direct CX gates between the corresponding physical qubits.
\end{theorem}
\begin{proof}
See Appendix~\ref{app:linear-size-encoding}.
\end{proof}
We next use the algebraic structure of $M_n$ to derive the stabilizer generators and logical Pauli operators of $\mathcal{C}_n$.

\subsection{Stabilizer and Logical Operators}

In order to analyze the access structure, we determine the stabilizer
generators and logical Pauli representatives of
$\mathcal C_n$.
These are obtained by conjugating the stabilizers of the
initial maximally entangled pairs and the input Pauli
operators, respectively.
The Clifford action of $U_{M_n}$ established below
ensures that the conjugated operators are again
Pauli operators.

For
\(
\mathbf c=(c_0,c_1,\ldots,c_n)^{\mathsf T}
\in\mathbb F_4^m,
\)
we write
\[
X_{AS}(\mathbf c)
\triangleq 
X_A(c_0)\otimes
\bigotimes_{j=1}^{n}X_{S_j}(c_j)
\]
and
\[
Z_{AS}(\mathbf c)
\triangleq 
Z_A(c_0)\otimes
\bigotimes_{j=1}^{n}Z_{S_j}(c_j).
\]
Operators act as the identity on registers not indicated
in their subscripts.

\begin{lemma}[Invertibility and Clifford action]
\label{lem:f4-matrix-clifford}
The matrix \(M_n\) is invertible for every \(n\geq1\),
and thus \(U_{M_n}\) is unitary. More precisely, the determinant satisfies
\[
\det(M_n)
=
1+m\omega
=
\begin{cases}
1, & m\text{ even},\\
\omega^2, & m\text{ odd}.
\end{cases}
\]
Moreover, the inverse is given by
\[
M_n^{-1}=I_m+\eta_m \Xi_m,
\]
where
\[
\eta_m
\triangleq 
\frac{\omega}{1+m\omega}
=
\begin{cases}
\omega, & m\text{ even},\\
\omega^2, & m\text{ odd}.
\end{cases}
\]
The associated unitary satisfies
\[
U_{M_n}X_{AS}(\mathbf a)U_{M_n}^{\dagger}
=
X_{AS}(M_n\mathbf a)
\]
and
\[
U_{M_n}Z_{AS}(\mathbf b)U_{M_n}^{\dagger}
=
Z_{AS}(M_n^{-1}\mathbf b)
\]
for all \(\mathbf a,\mathbf b\in\mathbb F_4^m\).
Hence \(U_{M_n}\) is a ququart Clifford unitary.
\end{lemma}

\begin{proof}
See Appendix~\ref{app:proof-of-lem-f4-matrix-clifford}.
\end{proof}

Before encoding, each pair \(\ket{\Phi_4}_{S_iN_i}\)
is stabilized by \(X_{S_i}(a)X_{N_i}(a)\) and
\(Z_{S_i}(b)Z_{N_i}(b)\) for all \(a,b\in\mathbb F_4\).
Conjugating these operators gives the stabilizer of
the encoded space. Conjugating the input Pauli operators
gives physical representatives of the logical Pauli
operators. We denote the standard basis vectors of $\mathbb{F}_4^m$ by
$\mathbf{e}_0,\ldots,\mathbf{e}_n$. Coordinate $0$ corresponds to
$A$, and coordinate $i$ corresponds to $S_i$ for $i\in[n]$.

\begin{lemma}[Stabilizer and logical operators]
\label{lem:f4-stabilizer}
The code \(\mathcal C_n\) is stabilized by the operators
\[
G_i^X(a)
\triangleq 
X_{AS}(aM_n\mathbf e_i)X_{N_i}(a)
\]
and
\[
G_i^Z(b)
\triangleq 
Z_{AS}(bM_n^{-1}\mathbf e_i)Z_{N_i}(b),
\]
where \(i\in[n]\) and \(a,b\in\mathbb F_4\).
The stabilizer group \(\mathcal S_n\) is generated by
\[
\left\{
G_i^X(1),G_i^X(\omega),
G_i^Z(1),G_i^Z(\omega):
i\in[n]
\right\}
\]
and has cardinality
\(
|\mathcal S_n|=4^{2n}.
\)
Physical representatives of the logical Pauli operators
\(X(a)\) and \(Z(b)\) may be chosen as
\[
\overline X(a)
\triangleq 
X_{AS}(aM_n\mathbf e_0)
\]
and
\[
\overline Z(b)
\triangleq 
Z_{AS}(bM_n^{-1}\mathbf e_0),
\qquad
a,b\in\mathbb F_4.
\]
They satisfy
\begin{equation}
\label{eq:logical-pauli-action}
\overline{X}(a)V_n = V_n X(a),
\qquad
\overline{Z}(b)V_n = V_n Z(b).
\end{equation}
\end{lemma}

\begin{proof}
See Appendix~\ref{app:proof-of-lem-f4-stabilizer}.
\end{proof}

The identities in \eqref{eq:logical-pauli-action}
mean that applying a logical Pauli representative after
encoding has the same effect as applying the corresponding
input Pauli operator before encoding. Multiplying a representative by a
stabilizer preserves its action on the code but can
change which registers it acts on. We account for this
freedom when determining the access structure.

The generators $G_i^X(a)$ and $G_i^Z(b)$ in 
Lemma~\ref{lem:f4-stabilizer} are purely of $X$-type and $Z$-type, respectively.
This structure allows the stabilizer and support constraints
on the $X$ and $Z$ labels to be analyzed separately,
as in Appendix~\ref{app:proofs-of-the-structural-lemmas}.
By the upcoming Lemma~\ref{lem:f4-two-qubit-realization}, the local identification $J$ preserves
$X$-type and $Z$-type Pauli operators. Therefore, the corresponding
binary code is also a CSS code.
With the stabilizer and CSS structure established, we next determine which subsets of shares are authorized and which are forbidden.

\subsection{Access Structure and Main Theorem}

We now determine which subsets of storage shares
are forbidden and which are authorized.
We use the occupancy profile from
Section~\ref{sec:preliminaries}, with each \(S_i\)
or \(N_i\) now representing one ququart, or equivalently
one complete two-qubit block.

The analysis uses the support of physical representatives
of logical Pauli operators. A representative is supported
entirely on \(B\) if it acts as the identity on every
register outside \(B\). 
All input dependence is carried by the nonidentity Pauli
components of the input state.
If no nontrivial logical Pauli representative is supported entirely
on \(B\), then each such representative has a traceless Pauli factor
on at least one register outside \(B\).
Tracing out the complement of \(B\) therefore removes all Pauli terms
that carry input dependence.
The following criterion is the stabilizer formulation of the standard erasure-correction and recovery--secrecy conditions \cite{gottesman2000theory}.

\begin{lemma}[Logical-support criterion]
\label{lem:logical-support}
We set
\(
\mathbf Q_n
\triangleq 
\{A,S_1,N_1,\ldots,S_n,N_n\},
\)
which is the complete set of registers in the
\((2n+1)\)-ququart isometric encoding.
For \(B\subseteq\mathbf Q_n\), we define its complement by
\(
\overline B
\triangleq 
\mathbf Q_n\setminus B.
\)
Then the following statements hold.
\begin{enumerate}
\item The subsystem $B$ is forbidden if and only if no nontrivial logical
Pauli operator has a representative supported entirely on $B$.

\item The subsystem $B$ is authorized if and only if $\overline{B}$ is forbidden,
or equivalently, if and only if no nontrivial logical Pauli
operator has a representative supported entirely on $\overline{B}$.
\end{enumerate}
\end{lemma}

\begin{proof}
See Appendix~\ref{app:proof-of-lem-logical-support}.
\end{proof}

\begin{remark}[Secrecy]
The reduced state of a forbidden subsystem is independent
of the input but need not be maximally mixed.
\end{remark}

The next two lemmas establish secrecy for the two
classes of forbidden profiles in the target access
structure.

\begin{lemma}[Secrecy when a pair is missing]
\label{lem:f4-zero-profile}
Every subset \(B\subseteq\mathcal{R}_n\) whose occupancy profile
contains a zero is forbidden.
\end{lemma}

\begin{proof}
See Appendix~\ref{app:proof-of-lem-f4-zero-profile}.
\end{proof}

\begin{lemma}[Secrecy with one share from each pair]
\label{lem:f4-one-per-pair}
For every integer $p\in\{0,\ldots,n\}$, the subset $B_{n,p}$ is forbidden.
By symmetry of the construction under permutations of the pairs,
every subset with occupancy profile $(1,\ldots,1)$ is therefore
forbidden.
\end{lemma}

\begin{proof}
See Appendix~\ref{app:proof-of-lem-f4-one-per-pair}.
\end{proof}

The proofs of Lemmas~\ref{lem:f4-zero-profile}--\ref{lem:f4-one-per-pair} use the fact that
$\omega$ and $\eta_m$ are nonzero.
The proof of Lemma~\ref{lem:f4-one-per-pair} additionally uses
$\omega,\eta_m\notin\mathbb F_2$.
Specifically, for a subset containing exactly one share
from each pair, we use \(r\in\{0,\ldots,n\}\) to denote the number of noise shares
it contains.
As shown in Appendix~\ref{app:proof-of-lem-f4-one-per-pair}, any logical Pauli representative
supported on the corresponding subsystem has logical labels $a,b$
satisfying
\[
\bigl(\omega^{-1}-(1+r)\bigr)a=0,
\qquad
\bigl(\eta_m^{-1}-(1+r)\bigr)b=0,
\]
where $r$ is reduced modulo two in both coefficients.
Because $1+r\in\mathbb F_2$, whereas
$\omega^{-1},\eta_m^{-1}\notin\mathbb F_2$,
both coefficients are nonzero, forcing $a=b=0$.

Over $\mathbb F_2$, taking $\omega=1$ with odd $n$ reduces
these equations to $ra=rb=0$.
For even $r$, they no longer force $a=b=0$.
This failure is consistent with the odd-$n$ impossibility
established in Theorem~\ref{thm:odd-n-no-go}.

For recovery, it suffices to examine subsets containing
one complete pair and exactly one share from every
remaining pair.
We show that the complement in the full isometric
encoding, including the output register $A$, is forbidden.
The logical-support criterion then guarantees exact recovery.
Any subset containing such a minimal subset can recover
the input after discarding the additional shares.
We then transfer these properties to two-qubit blocks
and combine the results in the main theorem.

\begin{lemma}[Minimal authorized subsets]
\label{lem:f4-minimal-authorized}
Every subset \(B\subseteq\mathcal R_n\) with occupancy
profile \((2,1,\ldots,1)\), up to a permutation of the
entries, is authorized.
\end{lemma}

\begin{proof}
See Appendix~\ref{app:proof-of-lem-f4-minimal-authorized}.
\end{proof}

\begin{lemma}[Two-qubit realization]
\label{lem:f4-two-qubit-realization}
For \(a=a_1+a_2\omega\) and \(b=b_1+b_2\omega\), with
\(a_1,a_2,b_1,b_2\in\mathbb F_2\), the local
identification \(J\) satisfies
\[
\begin{aligned}
JX(a)J^\dagger &= X^{a_1}\otimes X^{a_2},\\
JZ(b)J^\dagger &= Z^{b_2}\otimes Z^{b_1+b_2},
\end{aligned}
\]
where \(X\) and \(Z\) on the right-hand sides are the
usual single-qubit Pauli matrices.

Applying the local identification \(J\) to every register
maps \(\mathcal C_n\) to a binary stabilizer code on
\(4n+2\) physical qubits with a four-dimensional code
space. Each ququart register becomes one two-qubit block,
and secrecy and recoverability are preserved for every
subset of complete blocks.
\end{lemma}

\begin{proof}
See Appendix~\ref{app:proof-of-lem-f4-two-qubit-realization}.
\end{proof}

\begin{theorem}[Two-qubit-block stabilizer construction]
\label{thm:f4-perfect-construction}
For every \(n\geq1\), the isometric encoding \(V_n\)
and the associated storage channel \(\mathcal E_{A\to\mathcal R_n}\)
have the following properties.
\begin{enumerate}
\item
Every subset of \(\mathcal R_n\) whose occupancy
profile contains a zero is forbidden.

\item
Every subset of \(\mathcal R_n\) with occupancy
profile \((1,1,\ldots,1)\) is forbidden.

\item
Every subset of \(\mathcal R_n\) whose occupancy
profile contains no zero and has at least one entry
equal to \(2\) is authorized. The minimal authorized
profiles are \((2,1,\ldots,1)\), up to a permutation
of the entries.

\item
The code space \(\mathcal C_n=V_n(\mathcal H_A)\)
is an \([[2n+1,1,d_n]]_4\) stabilizer code, where
\[
d_n=
\begin{cases}
2,&n=1,\\
3,&n\geq2.
\end{cases}
\]
Here, distance is measured in ququart registers.

\item
The code obtained by applying $J$ to each ququart register
is an $[[4n+2,2,d_n]]_2$ binary stabilizer code, with distance
measured in individual physical qubits.
The physical qubits are grouped into \(2n+1\) two-qubit blocks.
Discarding the output block corresponding to \(A\)
gives the storage channel on \(2n\) blocks.
This channel satisfies the recovery and secrecy
conditions above for subsets of complete blocks.
\end{enumerate}
Thus, the target access structure is realized
with two-qubit blocks as shares for both odd and
even \(n\).
\end{theorem}

\begin{proof}[Proof of
Theorem~\ref{thm:f4-perfect-construction}]
Lemma~\ref{lem:f4-stabilizer} establishes the stabilizer
structure of \(\mathcal C_n\). The code occupies
\(2n+1\) ququart registers, and
\(|\mathcal S_n|=4^{2n}\). The code has dimension $\dim\mathcal{C}_n=4^{2n+1}/4^{2n}=4$
and thus encodes one logical ququart.
Appendix~\ref{app:f4-code-distance} proves that its
distance is \(d_n\).

Lemma~\ref{lem:f4-zero-profile} proves secrecy for every
profile containing a zero, while
Lemma~\ref{lem:f4-one-per-pair} proves secrecy for
\((1,\ldots,1)\).
These are precisely the forbidden profiles of the
target access structure.

Lemma~\ref{lem:f4-minimal-authorized} proves recovery
for every profile \((2,1,\ldots,1)\), up to permutation.
Every subset whose profile contains no zero and at least one
entry equal to $2$ contains such a minimal authorized subset.
It therefore permits exact recovery by discarding any additional
shares. Removing any share from a subset with profile
$(2,1,\ldots,1)$ produces a forbidden profile. Therefore, these authorized
subsets are minimal.

Finally, Lemma~\ref{lem:f4-two-qubit-realization}
gives the binary stabilizer realization.
Because \(J\) acts separately on each register,
it preserves the recovery and secrecy properties
for subsets of complete blocks.
\end{proof}

\begin{remark}[Loss of one storage block]
For $n\geq 2$, erasing any one storage block leaves
a subset with occupancy profile $(1,2,\ldots,2)$,
up to a permutation.
This subset is authorized by Theorem~\ref{thm:f4-perfect-construction}
and thus the input can still be recovered exactly.
\end{remark}
Whereas Lemma~\ref{lem:f4-minimal-authorized} establishes recoverability nonconstructively via complementarity, the next subsection gives an explicit Clifford decoding circuit for every minimal authorized subset.

\subsection{Decoding Construction}

For each minimal authorized subset $B$, we construct a
decoder that recovers the input on the signal register
of its complete pair.
Such a subset contains both $S_i$ and $N_i$ for one
index $i$ and exactly one share from every other pair.
The channel available on $B$ is
$\mathcal N_B \triangleq 
\operatorname{Tr}_{\mathcal R_n\setminus B}
\circ\mathcal E_{A\to\mathcal R_n}$.
We order its registers as
\(
B=(S_i,N_i,Q_{j_1},\ldots,Q_{j_{n-1}}),
\)
where $j_1,\ldots,j_{n-1}$ list the indices other than $i$
and $Q_j\in\{S_j,N_j\}$.
We use \(k\in\{0,\ldots,n-1\}\) to denote the number of indices $j\ne i$ for which
$Q_j=S_j$.

We set
\(
\alpha\triangleq\omega^2+k\)
and
\(\beta\triangleq\omega+n-k.
\)
All scalar arithmetic is over $\mathbb F_4$, and
the integers $k$ and $n-k$ are reduced modulo two
before being added to field elements.
We define the matrix \(L_{n,k}\) by
\begin{equation}
\label{eq:decoder-matrix}
L_{n,k}
\triangleq
\begin{pmatrix}
\alpha & \alpha+1 & \mathbf 1_{n-1}^{\mathsf T}\\
\beta & 1 & \mathbf 0_{n-1}^{\mathsf T}\\
\beta^2\mathbf 1_{n-1} & \mathbf 0_{n-1} & I_{n-1}
\end{pmatrix}.
\end{equation}
Empty blocks are omitted when $n=1$.
Because $\beta\in\{\omega,\omega^2\}$ and
$\det L_{n,k}=\beta^2\ne0$,
this matrix induces a unitary permutation of
the computational basis.

\begin{definition}[Decoding map]
\label{def:decoding-map}
For the subsystem $B$ ordered above, we define \(U_B\) by
\[
U_B|\mathbf y\rangle
\triangleq
|L_{n,k}\mathbf y\rangle,
\qquad
\mathbf y\in\mathbb F_4^{n+1}.
\]
The decoding channel is
\[
\mathcal D_B(\sigma_B)
\triangleq
\operatorname{Tr}_{B\setminus\{S_i\}}
\bigl(U_B\sigma_B U_B^\dagger\bigr),
\]
where the output register $S_i$ is identified with
the input system $A$.
\end{definition}

\begin{proposition}[Exact recovery on a minimal authorized subset]
\label{prop:exact-recovery}
For every minimal authorized subset $B$ and every input
state $\rho_A$, the decoding unitary $U_B$ satisfies
\begin{equation}
\label{eq:decoder-factorization}
  U_B\mathcal N_B(\rho_A)U_B^\dagger
  = \rho_A \otimes \frac{I_{4^n}}{4^n}.
\end{equation}
The first tensor factor is on $S_i$, and the remaining
$n$ registers are jointly maximally mixed.
Consequently, we have
$\mathcal D_B\circ\mathcal N_B=\operatorname{id}_A$.
\end{proposition}

\begin{proof}
Appendix~\ref{app:proof-of-lem-f4-minimal-authorized} proves the factorization for every matrix
unit $|s\rangle\langle t|$ with $s,t\in\mathbb F_4$. The result follows by linearity.
\end{proof}

\begin{theorem}[Linear-complexity decoding circuit]
\label{thm:linear-size-decoding}
For every $n\geq1$ and every minimal authorized subset $B$
in Definition~\ref{def:decoding-map}, the unitary $U_B$ can be
implemented using $4n+5$ CX gates and no additional ancillas.
Together with Theorem~\ref{thm:linear-size-encoding}, this gives
an encoding-and-decoding circuit using $12n+9$ CX gates and
$2n$ Hadamard gates, including preparation of the $n$
signal--noise Bell pairs.
These counts require direct CX gates between the corresponding
physical qubits.
\end{theorem}

\begin{proof}
See Appendix~\ref{app:linear-size-decoding}.
\end{proof}

\begin{remark}[Share dimension]
For every \(n\geq1\), the \(\mathbb F_4\) construction attains Gottesman's bound~\cite{gottesman2000theory} with both the input and each share having dimension four. The qutrit construction of Section~\ref{sec:qutrit-construction} also attains this bound for a single-qutrit input state, as does the Yamaguchi--Kempf construction for a single-qubit input state and even \(n\).
\end{remark}

In Section~\ref{sec:qiskit-validation}, we numerically validate exact recovery,
secrecy, and noise sensitivity for the $\mathbb{F}_4$ construction.

%% file: 6._Simulations_and_Applications.tex
\section{Qiskit Validation of Recovery, Secrecy, and Noise Sensitivity}
\label{sec:qiskit-validation}
We test exact recovery and secrecy for the $\mathbb F_4$
construction under ideal operations and evaluate recovery
fidelity under three error models.
The simulations are implemented in Qiskit and Qiskit Aer~\cite{javadiabhari2024quantum}.
Each ququart is represented by a block of two physical qubits, with the input occupying register $A$ during encoding.
Discarding the output block $A$ leaves the storage register $\mathcal R_n$.
In this setup, the encoder implements $U_{M_n}$ via the linear-complexity CX circuit of Theorem~\ref{thm:linear-size-encoding}, and each ququart Bell pair is prepared from two qubit Bell pairs.

In order to evaluate recovery, we prepare the test state
$\ket{\Phi_4}_{RA}\triangleq (1/2)\sum_{x\in\mathbb F_4}\ket{x}_R\ket{x}_A$,
where $A$ is the input and $R$ is an untouched reference.
After tracing out the other registers and averaging over unobserved
outcomes, we use \(\rho^{\mathrm{out}}_{R A_{\mathrm{out}}}\) to denote
the joint state of \(R\) and the decoded output \(A_{\mathrm{out}}\).
The recovery metric is the entanglement fidelity
\begin{equation}
F_e\triangleq\bra{\Phi_4}\rho^{\mathrm{out}}_{R A_{\mathrm{out}}}\ket{\Phi_4}.
\label{eq:qiskit-Fe}
\end{equation}
For the complete input--output map, the condition $F_e=1$ is equivalent to
exact recovery of every input state. The reference is used only
for verification, not by the decoder.

\subsection{Ideal Recovery and Secrecy}
\label{subsec:qiskit-ideal}
For $n=1,\ldots,6$, the decoder in Definition~\ref{def:decoding-map}
gives $F_e=1$ for all 321 tested minimal authorized
subsets using the reference-entangled input.
Exact stabilizer-tableau checks confirm that no
nontrivial logical Pauli operator of the full code
has a representative supported entirely on any of
the 147 tested forbidden subsets, establishing input
independence.
For each $n$, the forbidden cover consists of all
$2^n$ subsets with profile $(1,\ldots,1)$ and the $n$
subsets $\mathcal R_n\setminus\{S_i,N_i\}$ for an index $i\in[n]$.
Secrecy for their subsets follows by partial trace,
while recovery for supersets of minimal authorized
subsets follows by discarding additional shares.
Table~\ref{tab:storage} summarizes the tested instances.

\begin{table}[!htbp]
\centering
\caption{Ideal recovery and secrecy validation across all tested authorized and forbidden-cover subsets.}
\label{tab:storage}
\begin{tabular}{ccc}
\toprule
$n$ & Authorized subsets & Forbidden cover \\
\midrule
1 &   1 &  3 \\
2 &   4 &  6 \\
3 &  12 & 11 \\
4 &  32 & 20 \\
5 &  80 & 37 \\
6 & 192 & 70 \\
\bottomrule
\end{tabular}
\end{table}
\FloatBarrier
Having verified exact recovery and secrecy under ideal operations, we next evaluate recovery fidelity under physical noise.

\subsection{Recovery under Gate Noise, Relaxation, and Measurements}

\begin{figure*}[t]
\centering
\includegraphics[width=\textwidth]{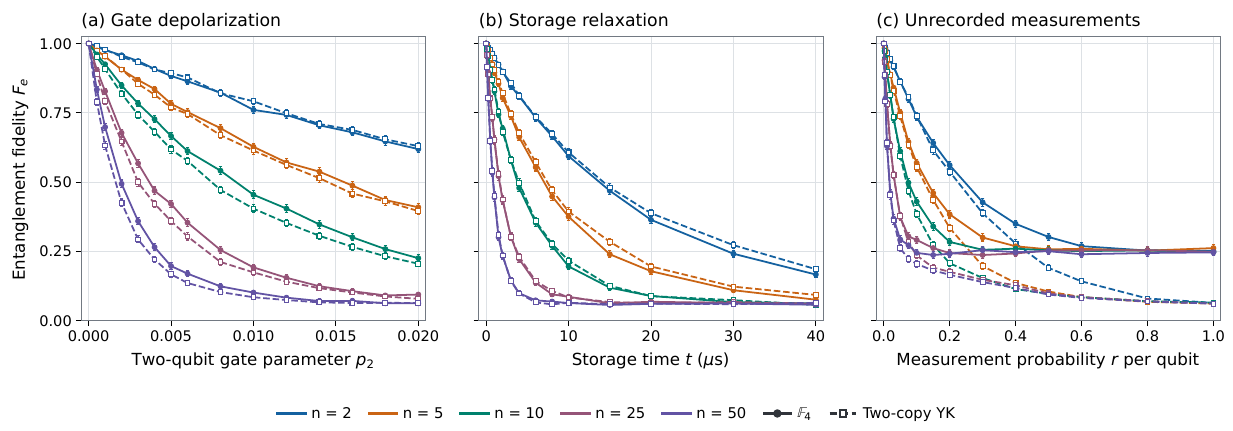}
\caption{Entanglement fidelity $F_e$ of linear $\mathbb{F}_4$ and two-copy YK
recovery from $B_1$ under gate noise, relaxation, and unrecorded measurements.}
\label{fig:noise-linear-yk}
\end{figure*}

We compare the recovery fidelity of the $\mathbb F_4$
construction and a two-copy Yamaguchi--Kempf (YK) baseline
for $n\in\{2,5,10,25,50\}$.
The baseline encodes and decodes the two input qubits
independently~\cite[Eqs.~(2) and~(5)]{yamaguchi2026encrypted}.
Both schemes use $4n$ storage qubits and the same two-qubit
input entangled with the reference $R$.
In each case, the decoder acts on
$B_1\triangleq\{S_1,N_1,\ldots,N_n\}$ without syndrome correction.
For $n=5$ and $n=25$, the YK baseline serves only as a recovery
benchmark because it does not realize the target access
structure.
We vary gate depolarization, storage relaxation, and
unrecorded computational-basis measurements in separate experiments.
Each plotted point estimates $F_e$ from $5000$ shots, with error bars giving pointwise $95\%$ Wilson binomial confidence intervals.
The dotted line in Fig.~\ref{fig:noise-linear-yk} marks the upper
bound $F_e=1/4$ for separable reference--output states.

\noindent\textit{Gate noise.}
We implement the $\mathbb F_4$ encoder and decoder using
the linear-complexity circuits of
Theorems~\ref{thm:linear-size-encoding}
and~\ref{thm:linear-size-decoding}, respectively.
The YK encoder uses parity circuits for its Pauli-string rotations,
and its decoder uses Bell-basis controls for the conditional Pauli
operations in Eq.~(5) of~\cite{yamaguchi2026encrypted}.
Both implementations are constructed directly from Hadamard ($H$), phase ($S$), and CX gates in the prescribed order, without transpiler optimization.
After each single-qubit or CX gate, respectively, we apply
\begin{equation}
\mathcal D_p^{(h)}(\sigma)
\triangleq(1-p)\sigma+p\frac{I_{2^h}}{2^h}\operatorname{Tr}\sigma,
\qquad h=1,2.
\end{equation}
Here \(p=p_h\in[0,1]\), with \(p_1=p_2/10\).
The channel parameter \(p_h\) is distinct from the average gate infidelity.
Reference-state preparation is ideal.
The noisy encoding includes preparation of the signal--noise Bell pairs.
With storage relaxation turned off, the gap in $F_e$ between the two
schemes varies with both $n$ and $p_2$ (see Fig.~\ref{fig:noise-linear-yk}(a)).
For example, at $p_2=0.002$ and $n=50$, the estimated fidelity is $0.4938$ for linear $\mathbb{F}_4$ versus $0.4254$ for two-copy YK.
At $p_2=0.02$, the estimated fidelity is higher for two-copy YK at $n=2$ and for the linear $\mathbb{F}_4$ construction at $n=5,10,25$, whereas at $n=50$ both values lie near the completely mixed floor $1/16=0.0625$ ($0.0626$ for linear $\mathbb{F}_4$ and $0.0640$ for two-copy YK).
Including Bell-pair preparation, the total CX counts for encoding and decoding are $12n+9$ for the linear $\mathbb{F}_4$ construction and $2(7n+1)=14n+2$ for the two-copy YK baseline.
The linear $\mathbb{F}_4$ circuit therefore uses more CX gates at $n=2$ ($33$ versus $30$), but fewer at $n=5$ ($69$ versus $72$), at $n=10$ ($129$ versus $142$), at $n=25$ ($309$ versus $352$), and at $n=50$ ($609$ versus $702$).
These are counts for the specified implementations, with no device routing or gate scheduling.

\begin{remark}[Circuit choice under gate noise]
The $\mathbb F_4$ simulations in Fig.~\ref{fig:noise-linear-yk} use the
linear-complexity encoder and decoder of Theorems~\ref{thm:linear-size-encoding}
and~\ref{thm:linear-size-decoding}, respectively.
At nonzero gate noise, these circuits do not maximize the entanglement fidelity $F_e$.
Appendix~\ref{app:alt-circuits} constructs an alternative pair-round implementation of the same ideal encoding and decoding channels using $11n+5$ total CX gates for odd $n\geq 3$ and $11n+7$ for even $n\geq 2$ (including Bell-pair preparation).
In the linear circuit for $U_{M_n}$, every CX gate acts on $A$, and thus later CX gates can propagate an error on $A$ to several signal qubits.
The pair-round encoder performs most additions between signal registers, reducing the number of noisy CX gates on $A$ from $304$ to $28$ for $n=50$.
In the linear decoder on $B_1$, every CX gate acts on the output register $S_1$, exposing it to depolarization at each gate.
The pair-round decoder sums the labels of $N_2,\ldots,N_n$ within the key registers before the final update of $S_1$, reducing the number of noisy CX gates on $S_1$ from $205$ to $11$ for $n=50$.
As reported in Table~\ref{tab:pair-round-gate-summary} and Fig.~\ref{fig:f4-pair-round-gate}a--e of Appendix~\ref{app:alt-validation}, at $n=50$ this raises $F_e$ from $0.4938$ to $0.6016$ at $p_2=0.002$ (versus $0.4254$ for two-copy YK) and from $0.1972$ to $0.3130$ at $p_2=0.005$ (versus $0.1674$ for two-copy YK), remaining above the separable bound $F_e=1/4$.
\end{remark}

\noindent\textit{Storage relaxation.}
Encoding and decoding are ideal in this experiment, with $p_1=p_2=0$.
Each stored physical qubit independently undergoes zero-temperature
amplitude-damping and dephasing relaxation for storage time $t$, with
energy-relaxation time $T_1=100\,\mu\mathrm{s}$ and dephasing time
$T_2=80\,\mu\mathrm{s}$.
For its single-qubit density matrix $\sigma$, the matrix elements evolve as
\begin{equation}
\sigma_{11}(t)=e^{-t/T_1}\sigma_{11}(0),
\qquad
\sigma_{01}(t)=e^{-t/T_2}\sigma_{01}(0).
\end{equation}
Panel~(b) varies $t$ with no gate noise or additional measurements.
Therefore, both schemes have $F_e=1$ at $t=0$ for all five values of $n$.
For each $n$, the two schemes have similar values of $F_e$ over the storage times shown.
Here storage is modeled as an idle interval with illustrative coherence parameters.

\noindent\textit{Unrecorded measurements.}
Each stored physical qubit is independently measured in the
computational basis with probability $r$, with the outcome unavailable
to the decoder.
Writing $P_z\triangleq|z\rangle\langle z|$, this gives
\begin{equation}
\begin{aligned}
\mathcal M_r(\sigma)
&\triangleq(1-r)\sigma+r\sum_{z=0}^{1}P_z\sigma P_z\\
&=\left(1-\frac{r}{2}\right)\sigma+\frac{r}{2}Z\sigma Z.
\end{aligned}
\end{equation}
Panel~(c) isolates this effect with ideal gates and no relaxation.
Under these conditions, the Pauli-mixture implementation is exactly equivalent to this
non-selective measurement channel.
At $r=1$, the unrecorded measurements completely dephase all stored
qubits in the computational basis. For the $\mathbb{F}_4$ construction,
the decoding unitary $U_{B_1}$ permutes computational basis states and
hence commutes with complete dephasing. With input
$|\Phi_4\rangle_{RA}$, this leaves an equal mixture of the four matching
basis pairs $|x\rangle_R|x\rangle_{A_{\mathrm{out}}}$.
For the implemented two-copy YK decoder, each nonidentity output Pauli
maps back to a Pauli string containing an $X$ or $Y$ factor on a measured
qubit. Complete dephasing sets all such expectation values to zero.
Therefore, the output is $I_4/4$ for every input and is independent of $R$.
The resulting joint states are
\[
\rho^{\mathbb{F}_4}_{RA_{\mathrm{out}}}
=\frac14\sum_{x=0}^{3}|xx\rangle\langle xx|,
\qquad
\rho^{\mathrm{YK}}_{RA_{\mathrm{out}}}
=\frac{I_R}{4}\otimes\frac{I_{A_{\mathrm{out}}}}{4},
\]
where $|xx\rangle\triangleq|x\rangle_R|x\rangle_{A_{\mathrm{out}}}$.
Using the definition of $F_e$, we obtain
\[
F_e^{\mathbb{F}_4}=4\cdot\frac14\cdot\frac14=\frac14,
\qquad
F_e^{\mathrm{YK}}=4\cdot\frac1{16}\cdot\frac14=\frac1{16}.
\]
Both limiting joint states are diagonal in the computational basis.
The gap as $r\to1$ thus reflects the classical correlations retained
by the $\mathbb{F}_4$ construction.
We summarize our main conclusions and remaining open problems in Section~\ref{sec:conclusion}.

%% file: 7._Conclusion.tex
\FloatBarrier
\section{Conclusion and Open Problems}
\label{sec:conclusion}

For a single-qubit input state and odd $n$, the minimum common share dimension
realizing the target access structure over all CPTP encodings is three.
Our parity obstruction establishes the lower bound, and our qutrit
construction attains it.
For every $n\geq 1$, our $\mathbb{F}_4$ CSS code realizes the same
access structure for an arbitrary two-qubit input state (and hence any single-qubit input state) using only two-qubit shares via
explicit linear-complexity and pair-round Clifford circuits.
Two open problems remain.

\begin{itemize}
\item \textbf{Asymmetric share dimensions.}
Theorem~\ref{thm:odd-n-no-go} requires all $n$ signal shares and the
noise share $N_1$ to be qubits.
At $n=1$, enlarging only $N_1$ to two qubits suffices via the quantum
one-time pad~\cite{ambainis2000private}, leaving open what minimum
key-share dimensions suffice when all clone shares remain single qubits
for odd $n\geq 3$.

\item \textbf{Approximate recovery and minimum leakage.}
When every authorized single-qubit subsystem is required only to admit
approximate recovery with entanglement fidelity at least $1-\varepsilon$
for an allowed error $\varepsilon\in[0,1]$ and odd $n$,
Theorem~\ref{thm:odd-n-no-go} implies nonzero leakage on at least one
forbidden subsystem.
Using a reference qubit $R$ to purify the maximally mixed input,
determining the minimum worst-case mutual information $I(R:B)_\Omega$
over all forbidden subsystems as a function of $n$ and $\varepsilon$
remains open.
\end{itemize}

%% file: 8._Appendix.tex
\section{Proof of Parity Obstruction Lemma}
\label{app:parity-obstruction}
\begin{proof}
We first show that the encoding maps the maximally mixed input state to the maximally mixed joint state of all $w$ shares.
We introduce a reference qubit \(R\cong A\) and define the normalized Choi state
\[
\Omega_{RQ_{1}\cdots Q_{w}}
\triangleq 
\left(
\operatorname{id}_{R}\otimes\mathcal{E}_{A\rightarrow Q_{1}\cdots Q_{w}}
\right)
\left(
\ket{\Phi_{2}}\!\bra{\Phi_{2}}_{RA}
\right).
\]
For each $j$, we write
\[
Q_{\widehat{j}}
\triangleq 
Q_{1}\cdots Q_{j-1}Q_{j+1}\cdots Q_{w}.
\]
Because the full system is authorized while $Q_{\widehat{j}}$ is forbidden, Lemma~\ref{lem:reference-criterion} gives
\[
I(R:Q_{1}\cdots Q_{w})_{\Omega}=2,
\qquad
I(R:Q_{\widehat{j}})_{\Omega}=0.
\]
The chain rule therefore yields
\[
I(R:Q_{j}\mid Q_{\widehat{j}})_{\Omega}=2.
\]
On the other hand,
\[
\begin{aligned}
2
&= I(R:Q_j\mid Q_{\widehat j})_\Omega\\
&= S(Q_j\mid Q_{\widehat j})_\Omega
   -S(Q_j\mid RQ_{\widehat j})_\Omega\\
&\leq S(Q_j\mid Q_{\widehat j})_\Omega
   +S(Q_j)_\Omega\\
&\leq 2S(Q_j)_\Omega\\
&\leq 2.
\end{aligned}
\]
The first inequality follows from the Araki--Lieb
inequality, the second from subadditivity, and the
last from the fact that \(Q_j\) is a qubit.
Because the two endpoints are equal, every inequality
is saturated. Hence
\[
S(Q_j)_\Omega=1,
\qquad
S(Q_j\mid Q_{\widehat j})_\Omega=S(Q_j)_\Omega.
\]
The first equality implies that \(Q_j\) is maximally
mixed, while the second gives
\[
I(Q_j:Q_{\widehat j})_\Omega=0.
\]
Thus every share is maximally mixed and independent of all the remaining shares. In order to show that the joint state satisfying the above conditions is maximally mixed, we proceed by induction on the number of shares.
For $w=1$, the claim is immediate. For $w>1$, we first factor out
the marginal on $Q_1$. For each $j>1$, the joint state factors as
$\Omega_{Q_j}\otimes\Omega_{Q_{\widehat j}}$.
Because $Q_1$ is part of $Q_{\widehat j}$, tracing out $Q_1$ acts only
on the second factor and preserves the product form. By induction, the joint state is
the product of its single-qubit marginals. Because each marginal is
maximally mixed, we obtain
\[
\Omega_{Q_1\cdots Q_w}=\frac{I_{Q_1\cdots Q_w}}{2^w}.
\]
Equivalently,
\begin{equation}
\label{eq:maximally-mixed-output}
\mathcal{E}_{A\rightarrow Q_{1}\cdots Q_{w}}\!\left(\frac{I_A}{2}\right)
= \frac{I_{Q_1\cdots Q_w}}{2^w}.
\end{equation}

Because the full system is authorized, the channel $\mathcal{E}$ has a CPTP left inverse.
The construction of Nayak and Sen~\cite[Theorem~2.1]{nayak2007invertible} gives an isometry $V:A\otimes K_0\to Q_1\cdots Q_w$ that implements $\mathcal{E}_{A\rightarrow Q_{1}\cdots Q_{w}}$ with a fixed ancilla state on $K_0$.
Because $\dim(Q_1\cdots Q_w)=2^w$, the isometry condition requires $2\dim K_0\leq 2^w$.
Thus $K_0$ embeds into a $(w-1)$-qubit space $K$, and $V$ extends to a unitary $U:A\otimes K\to Q_1\cdots Q_w$.
Writing $\rho_K$ for the fixed ancilla state viewed on $K$, we obtain
\[
  \mathcal{E}_{A\rightarrow Q_{1}\cdots Q_{w}}(\rho)=U(\rho\otimes\rho_K)U^\dagger
\]
for every input state $\rho$.

Using Eq.~\eqref{eq:maximally-mixed-output}, we obtain
\[
    \frac{I_A}{2}\otimes\rho_K
    =
    U^\dagger\mathcal{E}_{A\rightarrow Q_{1}\cdots Q_{w}}\!\left(\frac{I_A}{2}\right)U
    =
    \frac{I_A\otimes I_K}{2^w}.
\]
Taking the partial trace over $A$ gives
\[
    \rho_K=\frac{I_K}{2^{w-1}}.
\]
Consequently,
\[
    \mathcal{E}_{A\rightarrow Q_{1}\cdots Q_{w}}(\rho)
    =
    U\left(\rho\otimes\frac{I_K}{2^{w-1}}\right)U^\dagger.
\]

We define the encoded Pauli operators
\[
L_{X}
\triangleq 
U(X\otimes I_{K})U^{\dagger},
\qquad
L_{Y}
\triangleq 
U(Y\otimes I_{K})U^{\dagger},
\qquad
L_{Z}
\triangleq 
U(Z\otimes I_{K})U^{\dagger}.
\]
They satisfy the usual Pauli relations,
\[
L_{X}L_{Y}=\iota L_{Z},
\qquad
L_{Y}L_{X}=-\iota L_{Z}.
\]
For an input state
\[
\rho
=
\frac{1}{2}
\left(
I+xX+yY+zZ
\right)
\]
with \((x,y,z)\) in the Bloch ball, 
the encoded state is
\[
\mathcal{E}_{A\rightarrow Q_{1}\cdots Q_{w}}(\rho)
=
\frac{1}{2^{w}}
\left(
I+xL_{X}+yL_{Y}+zL_{Z}
\right).
\]
Tracing out any single share leaves a forbidden subsystem whose reduced
state is independent of $(x,y,z)$. Because the Bloch ball has nonempty
interior, this independence implies that
\[
\operatorname{Tr}_{Q_{j}}(L_{P})=0
\]
for every $j\in\{1,\ldots,w\}$ and every $P\in\{X,Y,Z\}$.

We expand $L_P$ in the $w$-qubit Pauli basis. The partial-trace
conditions force every Pauli string with a nonzero coefficient
to act nontrivially on all $w$ shares and thus to have full weight $w$.

We use the standard $w$-qubit spin-flip map
\cite{wootters1998entanglement}, extended complex-linearly
to arbitrary operators.
\[
\Theta_w(M)
\triangleq 
Y^{\otimes w}M^{\mathsf T}Y^{\otimes w}.
\]
This map is complex-linear and reverses operator products.
\[
\Theta_w(M_1M_2)
=
\Theta_w(M_2)\Theta_w(M_1).
\]
Moreover,
\[
YI^{\mathsf{T}}Y=I,
\qquad
YP^{\mathsf{T}}Y=-P
\quad
\text{for }
P\in\{X,Y,Z\}.
\]
Because every Pauli string occurring in $L_{P}$ has weight $w$,
\[
\Theta_{w}(L_{P})
=
(-1)^{w}L_{P}.
\]
Applying $\Theta_{w}$ to $L_{X}L_{Y}=\iota L_{Z}$ gives
\[
\begin{aligned}
-\iota L_{Z}
&=
L_{Y}L_{X}                                                   \\
&=
\Theta_{w}(L_{Y})\Theta_{w}(L_{X})                           \\
&=
\Theta_{w}(L_{X}L_{Y})                                       \\
&=
\iota (-1)^{w}L_{Z}.
\end{aligned}
\]
Because $L_Z$ is unitary and hence nonzero, this implies
\[
(-1)^{w}=-1,
\]
which means that $w$ is odd.

For the converse, the case $w=1$ is realized by the identity
channel. For odd \(w\geq 3\), we set \(n\triangleq w-1\), which is even.
We examine the Yamaguchi--Kempf storage channel
\(\mathcal{E}_{A\to \mathcal{R}_n}\) with \(n\) signal--noise pairs.
For even $n$, the Yamaguchi--Kempf encoding permits exact recovery from
any subset containing at least one share from each pair and both shares from at least one pair, while every other subset is forbidden.

We retain the shares in the subset
\[
M\triangleq\{S_1,N_1,S_2,\ldots,S_n\}
\]
and define
\[
\mathcal{E}_{A\to M}
\triangleq
\operatorname{Tr}_{\mathcal{R}_n\setminus M}
\circ \mathcal{E}_{A\to \mathcal{R}_n}.
\]
This is a CPTP channel encoding a qubit into
$|M|=n+1=w$ qubit shares.
The subset $M$ is authorized because its occupancy
profile is $(2,1,\ldots,1)$.
Removing either $S_1$ or $N_1$ leaves a subset with
profile $(1,\ldots,1)$, which is forbidden because $n$ is even.
Removing $S_j$ for any $2\le j\le n$ leaves no share from
the $j$-th pair and therefore also produces a forbidden
subset.
Thus $\mathcal{E}_{A\to M}$ satisfies all the required
conditions, proving the converse.
\end{proof}

\section{Finite-Field and Stabilizer Preliminaries}
\label{app:f4-stabilizer-preliminaries}

This appendix collects the finite-field notation,
Pauli operators, and stabilizer conventions used in
the two-qubit-block construction.

\subsection{The Field
\texorpdfstring{$\mathbb F_4$}{F4} and the Absolute Trace}

\begin{definition}[The field \(\mathbb F_4\)]
The binary field \(\mathbb{F}_2\) consists of the two elements \(0\) and \(1\).
The field with four elements is
\[
\mathbb F_4
=
\mathbb F_2(\omega)
=
\{0,1,\omega,\omega^2\},
\qquad
\omega^2+\omega+1=0.
\]
Arithmetic is performed in characteristic two.
\end{definition}

In particular, the field element $\omega$ satisfies \(\omega^2=1+\omega\) and \(\omega^3=1\).
Every \(x\in\mathbb F_4\) has a unique representation
\[
x=x_1+x_2\omega,
\qquad x_1,x_2\in\mathbb F_2.
\]
Relative to the basis \(\{1,\omega\}\), the coordinate
correspondence is
\[
0\leftrightarrow(0,0),
\quad
1\leftrightarrow(1,0),
\quad
\omega\leftrightarrow(0,1),
\quad
\omega^2\leftrightarrow(1,1).
\]

\begin{definition}[Absolute trace]
Following Lidl and Niederreiter~\cite[Chap.~2, Sec.~3]{lidl1997finite},
we define the absolute trace by
\[
  \operatorname{tr}_{4/2}\colon \mathbb{F}_4 \to \mathbb{F}_2,
  \qquad
  \operatorname{tr}_{4/2}(x) \triangleq x+x^2.
\]
\end{definition}

For \(x=x_1+x_2\omega\), this gives
\[
\operatorname{tr}_{4/2}(x_1+x_2\omega)=x_2.
\]
We distinguish the field trace
\(\operatorname{tr}_{4/2}\) from the operator trace
\(\operatorname{Tr}\).

\subsection{Pauli Operators over
\texorpdfstring{$\mathbb F_4$}{F4}}

We define the complex Hilbert space of a ququart by
\[
\mathcal{H}_4 \triangleq  \operatorname{span}\{|x\rangle : x\in\mathbb{F}_4\},
\]
where the four states \(|x\rangle\) form an orthonormal basis.

\begin{definition}[Finite-field Pauli operators]
For \(a,b\in\mathbb F_4\), we define
\[
X(a)\ket{x}\triangleq \ket{x+a},
\qquad
Z(b)\ket{x}
\triangleq 
(-1)^{\operatorname{tr}_{4/2}(bx)}\ket{x},
\]
and
\[
W(a,b)\triangleq  X(a)Z(b).
\]
For \(\mathbf a,\mathbf b\in\mathbb F_4^w\), we write
\[
W(\mathbf a,\mathbf b)
\triangleq 
\bigotimes_{j=1}^{w}W(a_j,b_j).
\]
We use the Pauli group including scalar phases,
\[
\mathcal P_w^{(4)}
\triangleq 
\left\{
\varepsilon W(\mathbf a,\mathbf b):
\varepsilon\in\{+1,-1\},\
\mathbf a,\mathbf b\in\mathbb F_4^w
\right\}.
\]
\end{definition}

The shift and phase operators satisfy
\[
Z(b)X(a)
=
(-1)^{\operatorname{tr}_{4/2}(ab)}X(a)Z(b).
\]
These are the finite-field Pauli operators used in
the nonbinary stabilizer formalism~\cite{ketkar2006nonbinary}.

\subsection{Stabilizer Codes}

\begin{definition}[Ququart stabilizer code]
An Abelian subgroup
\[
\mathcal S\leq\mathcal P_w^{(4)}
\]
is a stabilizer group if it contains no scalar
multiple of the identity other than \(I\).
In the stabilizer formalism of Ketkar et al.~\cite{ketkar2006nonbinary},
the code of $\mathcal S$ is the common $+1$-eigenspace
\[
\mathcal C(\mathcal S)
\triangleq 
\left\{
\ket{\psi}\in\mathcal H_4^{\otimes w}:
g\ket{\psi}=\ket{\psi}
\text{ for every }g\in\mathcal S
\right\}.
\]
\end{definition}

\begin{remark}[Projector and code dimension]
The orthogonal projector onto \(\mathcal C(\mathcal S)\)
is
\[
P_{\mathcal C}
=
\frac{1}{|\mathcal S|}
\sum_{g\in\mathcal S}g,
\]
and
\[
\dim\mathcal C(\mathcal S)
=
\frac{4^w}{|\mathcal S|}.
\]
In particular, if \(|\mathcal S|=4^{w-\nu}\) for an
integer \(\nu\), the code has dimension \(4^\nu\) and
encodes \(\nu\) logical ququarts. We denote its
parameters by \([[w,\nu]]_4\) when the distance is
not specified.
\end{remark}

The Pauli normalizer of \(\mathcal{S}\) is
\[
N(\mathcal{S})
\triangleq  \bigl\{P\in\mathcal{P}_w^{(4)} :
P\mathcal{S}P^\dagger=\mathcal{S}\bigr\}.
\]
For \(P=\pm W(\mathbf a,\mathbf b)\), we define its weight by
\[
\operatorname{wt}(P)
\triangleq 
\left|\{j\in[w]:(a_j,b_j)\neq(0,0)\}\right|.
\]

\begin{definition}[Code distance]
For a stabilizer code with
\(\dim\mathcal C(\mathcal S)>1\), its distance is
\[
d
\triangleq 
\min\left\{
\operatorname{wt}(P):
P\in N(\mathcal S),\
P\neq\pm g\text{ for every }g\in\mathcal S
\right\}.
\]
A code encoding \(\nu\) logical ququarts with distance
\(d\) is denoted by \([[w,\nu,d]]_4\)~\cite{ketkar2006nonbinary}.
\end{definition}

\begin{remark}[Block weight]
The weight defined above counts ququart positions,
or equivalently two-qubit blocks, on which a Pauli
operator acts nontrivially. It need not equal the
number of individual qubits on which the corresponding
binary Pauli operator acts nontrivially.
\end{remark}

\section{Proofs for the \texorpdfstring{$\mathbb{F}_4$}{F4} Construction}
\label{app:proofs-of-the-structural-lemmas}

This appendix proves the linear gate count and the structural
results used in Section~\ref{sec:two-qubit-block-construction}.
We first prove Theorem~\ref{thm:linear-size-encoding} and  Theorem~\ref{thm:linear-size-decoding}, then
establish the Clifford action, identify the stabilizer and
logical operators, and prove the logical-support criterion.
We then determine the access structure, verify the
two-qubit-block realization, and prove the distance statements.

\subsection{Linear-Complexity Encoding Circuit}
\label{app:linear-size-encoding}
\begin{proof}[Proof of Theorem~\ref{thm:linear-size-encoding}]
We take a computational-basis state
\[
|s\rangle_A\bigotimes_{i=1}^n |x_i\rangle_{S_i},
\qquad s,x_1,\ldots,x_n\in\mathbb F_4,
\]
and write
\[
t\triangleq s+\sum_{i=1}^n x_i.
\]
All arithmetic below is over $\mathbb F_4$.

Adding one register to another means applying the
controlled-addition gate
\[
|u\rangle|v\rangle\longmapsto
|u\rangle|v+u\rangle,
\]
with the first register as the control.
Multiplication by a nonzero $c\in\mathbb F_4$ means
the single-block gate
\[
|u\rangle\longmapsto|cu\rangle.
\]
Both operations permute the computational basis.

We set
\[
\kappa_n\triangleq
\begin{cases}
\omega, & n \text{ even},\\
\omega^2, & n \text{ odd}.
\end{cases}
\]
We implement \(U_{M_n}\) in the following five steps.
\begin{enumerate}
\item We add each $S_i$ to $A$.
\item We multiply $A$ by $\omega$.
\item We add $A$ to each $S_i$.
\item We multiply $A$ by $\kappa_n$.
\item We add each $S_i$ to $A$ again, using its updated label.
\end{enumerate}
The corresponding basis-state transformations are
\[
\begin{aligned}
&|s\rangle_A
 \bigotimes_{i=1}^n |x_i\rangle_{S_i}\\
{}\longmapsto{}&
|t\rangle_A
 \bigotimes_{i=1}^n |x_i\rangle_{S_i}\\
{}\longmapsto{}&
|\omega t\rangle_A
 \bigotimes_{i=1}^n |x_i\rangle_{S_i}\\
{}\longmapsto{}&
|\omega t\rangle_A
 \bigotimes_{i=1}^n |x_i+\omega t\rangle_{S_i}\\
{}\longmapsto{}&
|\kappa_n\omega t\rangle_A
 \bigotimes_{i=1}^n |x_i+\omega t\rangle_{S_i}\\
{}\longmapsto{}&
|s+\omega t\rangle_A
 \bigotimes_{i=1}^n |x_i+\omega t\rangle_{S_i}.
\end{aligned}
\]
In order to verify the final label of $A$, we note that
\[
\kappa_n\omega+n\omega
=
1+\omega
\] for both odd and even \(n\).
Therefore,
\[
\begin{aligned}
\kappa_n\omega t+\sum_{i=1}^n(x_i+\omega t)
&=(1+\omega)t+\sum_{i=1}^n x_i\\
&=s+\omega t.
\end{aligned}
\]
Because $M_n=I_{n+1}+\omega\mathbf{1}_{n+1}
\mathbf{1}_{n+1}^{\mathsf T}$, this is precisely the action
of $U_{M_n}$ on the computational basis.
By linearity, the same circuit implements $U_{M_n}$
on arbitrary input states.

Under $J$, each controlled addition uses two CX gates.
For $u=u_1+u_2\omega$, multiplication by $\omega$ acts as
\[
(u_1,u_2)\longmapsto(u_2,u_1+u_2).
\]
It is implemented by a CX from the first qubit to the
second, followed by a CX from the second to the first.
Multiplication by $\omega^2$ uses these two gates in
reverse order.
Thus the three rounds of $n$ controlled additions and
the two multiplications use $6n+4$ CX gates in total,
with no additional ancillas.

Preparing the $n$ states $|\Phi_4\rangle_{S_iN_i}$
requires another $2n$ CX gates and $2n$ Hadamard gates.
Hence $V_n$ uses $8n+4$ CX gates and $2n$ Hadamard gates.
\end{proof}

\subsection{Linear-Complexity Decoding Circuit}
\label{app:linear-size-decoding}

\begin{proof}[Proof of Theorem~\ref{thm:linear-size-decoding}]
We order the registers in \(B\) as
\((S_i,N_i,Q_{j_1},\ldots,Q_{j_{n-1}})\)
and track the basis state
\[
|u\rangle_{S_i}|v\rangle_{N_i}
\bigotimes_{\ell=1}^{n-1}|w_\ell\rangle_{Q_{j_\ell}},
\qquad u,v,w_\ell\in\mathbb F_4.
\]
Here $u,v,w_\ell$ denote the labels before decoding.
The integer $k$ counts the singleton signal registers in $B$,
and
\[
\alpha=\omega^2+k,
\qquad
\beta=\omega+n-k.
\]
All arithmetic is over $\mathbb F_4$ and thus integer coefficients
are reduced modulo two.
Adding a control register to a target register means
$|a\rangle|b\rangle\mapsto|a\rangle|b+a\rangle$, and
multiplying a register by $c\neq0$ means
$|a\rangle\mapsto|ca\rangle$.

We first multiply the label of \(S_i\) by \(\beta\) and then add
the result to the label of \(N_i\). The state becomes
\[
|\beta u\rangle_{S_i}|v+\beta u\rangle_{N_i}
\bigotimes_{\ell=1}^{n-1}|w_\ell\rangle_{Q_{j_\ell}}.
\]
We multiply the label of \(S_i\) by \(\beta\) once more and then
add the result to the label of each \(Q_{j_\ell}\). This gives
\[
|\beta^2u\rangle_{S_i}|v+\beta u\rangle_{N_i}
\bigotimes_{\ell=1}^{n-1}
|w_\ell+\beta^2u\rangle_{Q_{j_\ell}}.
\]
Finally, we update the label of \(S_i\) by adding \((\alpha+1)\)
times the current label of \(N_i\) and then the current label
of each \(Q_{j_\ell}\).
The labels of $N_i$ and the $Q_{j_\ell}$ are unchanged in
this last step.

Because $\beta=\alpha+1$ for even $n$ and $\beta=\alpha$
for odd $n$,
\[
n\beta^2+(\alpha+1)\beta
=
\begin{cases}
(\alpha+1)^2=\alpha, & n\text{ even},\\
\alpha^2+(\alpha+1)\alpha=\alpha, & n\text{ odd}.
\end{cases}
\]
Here $\alpha\in\{\omega,\omega^2\}$ and thus
$\alpha^2+\alpha+1=0$.
Thus the final label of $S_i$ is
\[
\begin{aligned}
&\beta^2u+(\alpha+1)(v+\beta u)
  +\sum_{\ell=1}^{n-1}(w_\ell+\beta^2u)\\
&\quad=\bigl[n\beta^2+(\alpha+1)\beta\bigr]u
  +(\alpha+1)v+\sum_{\ell=1}^{n-1}w_\ell\\
&\quad=\alpha u+(\alpha+1)v+\sum_{\ell=1}^{n-1}w_\ell.
\end{aligned}
\]
Together with the other labels $v+\beta u$ and
$w_\ell+\beta^2u$, this is exactly
$L_{n,k}(u,v,w_1,\ldots,w_{n-1})^\mathsf T$.
Every gate is a computational-basis permutation. Therefore, by linearity,
the circuit implements $U_B$ on arbitrary states and hence
realizes the same decoding channel $\mathcal D_B$.
For $n=1$, the products and sums over $\ell$ are empty.

Under $J$, multiplication by
$\beta\in\{\omega,\omega^2\}$ uses two CX gates.
In order to count the gates for controlled addition, we write
$a=a_1+a_2\omega$ and $b=b_1+b_2\omega$,
where $a_1,a_2,b_1,b_2\in\mathbb F_2$.
The map
$|a\rangle|b\rangle\mapsto|a\rangle|b+ca\rangle$
leaves the control register unchanged and updates the
target bits as
\[
(b_1,b_2)\longmapsto
\begin{cases}
(b_1+a_1,\;b_2+a_2), & c=1,\\
(b_1+a_2,\;b_2+a_1+a_2), & c=\omega,\\
(b_1+a_1+a_2,\;b_2+a_1), & c=\omega^2.
\end{cases}
\]
All additions in these bit labels are modulo two.
Each addition of a control bit to a target bit is
implemented by one CX gate.
Thus ordinary controlled addition uses two CX gates,
while controlled addition with coefficient
$\omega$ or $\omega^2$ uses three.

The circuit therefore uses two scalar multiplications,
$2n-1$ ordinary controlled additions, and one controlled
addition with coefficient $\alpha+1$, giving
\[
2\cdot2+2(2n-1)+3=4n+5
\]
CX gates, with no additional ancillas.
Adding the encoding cost in
Theorem~\ref{thm:linear-size-encoding} gives
$12n+9$ CX gates and $2n$ Hadamard gates in total.
\end{proof}

\subsection{Proof of Lemma~\ref{lem:f4-matrix-clifford}}
\label{app:proof-of-lem-f4-matrix-clifford}

\begin{proof}
With \(m=n+1\) and \(\Xi_m=\mathbf{1}_m\mathbf{1}_m^{\mathsf{T}}\),
the matrix determinant lemma gives
\[
\det(M_n)
=
\det(I_m+\omega\mathbf 1_m\mathbf 1_m^{\mathsf T})
=
1+\omega\mathbf 1_m^{\mathsf T}\mathbf 1_m
=
1+m\omega.
\]
Because \(\mathbb F_4\) has characteristic two, this
equals \(1\) when \(m\) is even and
\(1+\omega=\omega^2\) when \(m\) is odd.
Thus \(M_n\) is invertible, and \(U_{M_n}\) is
unitary because it permutes the computational basis.
We recall $\eta_m=\omega/(1+m\omega)$. Because $\Xi_m^2=m\Xi_m$,
\[
(I_m+\omega \Xi_m)(I_m+\eta_m\Xi_m)
=
I_m+(\omega+\eta_m+m\omega\eta_m)\Xi_m
=
I_m.
\]
Hence $M_n^{-1}=I_m+\eta_m\Xi_m$.

In order to determine the Clifford action, we write
\[
U_{M_n}
=
\sum_{\mathbf x\in\mathbb F_4^m}
\ket{M_n\mathbf x}\!\bra{\mathbf x}.
\]
For any \(\mathbf a\in\mathbb F_4^m\), multiplication
with the shift operator gives
\[
\begin{aligned}
U_{M_n}X_{AS}(\mathbf a)U_{M_n}^{\dagger}
&=
\sum_{\mathbf x\in\mathbb F_4^m}
\ket{M_n(\mathbf x+\mathbf a)}\!\bra{M_n\mathbf x}
\\
&=
\sum_{\mathbf y\in\mathbb F_4^m}
\ket{\mathbf y+M_n\mathbf a}\!\bra{\mathbf y}
\\
&=X_{AS}(M_n\mathbf a),
\end{aligned}
\]
where \(\mathbf y=M_n\mathbf x\).
Similarly, for any \(\mathbf b\in\mathbb F_4^m\),
\[
\begin{aligned}
U_{M_n}Z_{AS}(\mathbf b)U_{M_n}^{\dagger}
&=
\sum_{\mathbf x\in\mathbb F_4^m}
(-1)^{\operatorname{tr}_{4/2}(\mathbf b^{\mathsf T}\mathbf x)}
\ket{M_n\mathbf x}\!\bra{M_n\mathbf x}
\\
&=
\sum_{\mathbf y\in\mathbb F_4^m}
(-1)^{\operatorname{tr}_{4/2}((M_n^{-1}\mathbf b)^{\mathsf T}\mathbf y)}
\ket{\mathbf y}\!\bra{\mathbf y}
\\
&=Z_{AS}(M_n^{-1}\mathbf b).
\end{aligned}
\]
Conjugation by $U_{M_n}$ maps shift and phase operators to
Pauli operators and preserves products. The operator $U_{M_n}$ is therefore a Clifford unitary.
\end{proof}

\subsection{Proof of Lemma~\ref{lem:f4-stabilizer}}
\label{app:proof-of-lem-f4-stabilizer}

\begin{proof}
Before encoding, the \(i\)-th maximally entangled
pair is stabilized by
\[
X_{S_i}(a)X_{N_i}(a),
\qquad
Z_{S_i}(b)Z_{N_i}(b),
\qquad a,b\in\mathbb F_4.
\]
Taking \(a,b\in\{1,\omega\}\) gives four independent
commuting generators of order two for each pair.
Together, the \(4n\) generators have common
\(+1\)-eigenspace
\[
\mathcal H_A\otimes
\operatorname{span}
\left\{
\bigotimes_{i=1}^{n}\ket{\Phi_4}_{S_iN_i}
\right\}.
\]

By Lemma~\ref{lem:f4-matrix-clifford}, conjugation
by \(U_{M_n}\), acting as the identity on the noise
registers, maps these generators to
\[
\left\{
G_i^X(1),\ G_i^X(\omega),\
G_i^Z(1),\ G_i^Z(\omega):i\in[n]
\right\}.
\]
Unitary conjugation preserves commutation,
independence, and the absence of nontrivial scalar
elements. The resulting stabilizer group therefore
has cardinality
\[
|\mathcal S_n|=2^{4n}=4^{2n},
\]
and its common \(+1\)-eigenspace is exactly
\(\mathcal C_n\). In particular,
\[
\dim\mathcal C_n
=\frac{4^{2n+1}}{4^{2n}}
=4.
\]

Finally, conjugating the input operators \(X_A(a)\)
and \(Z_A(b)\) gives the stated logical operators
\(\overline X(a)\) and \(\overline Z(b)\).
Their action on encoded states satisfies
\[
\overline X(a)V_n=V_nX(a),
\qquad
\overline Z(b)V_n=V_nZ(b).
\]
Thus they implement the corresponding Pauli
operations on the input ququart.
\end{proof}

\subsection{Proof of Lemma~\ref{lem:logical-support}}
\label{app:proof-of-lem-logical-support}

\begin{proof}
The operator \(P_{\mathcal{C}_n}=V_nV_n^\dagger\) projects onto
the code space. We write
\[
W(a,b)=X(a)Z(b),
\qquad
\overline W(a,b)\triangleq\overline X(a)\overline Z(b).
\]
An arbitrary input state has the Pauli expansion
\[
\rho_A
=\frac14\left[
I_A+\sum_{(a,b)\neq(0,0)}c_{ab}W(a,b)
\right],
\]
where the sum is over \(a,b\in\mathbb F_4\) and
\(c_{ab}\triangleq\operatorname{Tr}\!\left(W(a,b)^\dagger\rho_A\right)\).
Because \(\overline W(a,b)V_n=V_nW(a,b)\), encoding gives
\[
V_n\rho_A V_n^\dagger
=\frac14 P_{\mathcal C_n}
+\frac14\sum_{(a,b)\neq(0,0)}
c_{ab}\overline W(a,b)P_{\mathcal C_n}.
\]
The stabilizer expression for the projector gives
\[
\overline W(a,b)P_{\mathcal C_n}
=\frac{1}{|\mathcal S_n|}
\sum_{g\in\mathcal S_n}\overline W(a,b)g.
\]
The summands are the physical Pauli representatives
with logical action \(W(a,b)\). Taking the partial trace over $\overline{B}$ removes every summand
that acts nontrivially there.
Because the surviving representatives act as the identity on
$\overline{B}$, proportionality of two distinct representatives on
$B$ would imply a nontrivial stabilizer element proportional
to $I$, which $\mathcal S_n$ excludes.
Thus, the remaining Pauli operators on $B$ are linearly independent
and cannot cancel.

If no nontrivial logical Pauli representative is
supported entirely on \(B\), all terms with
\((a,b)\neq(0,0)\) vanish under the partial trace.
Consequently,
\[
\rho_B
=\operatorname{Tr}_{\overline B}\!\left(V_n\rho_A V_n^\dagger\right)
=\frac14\operatorname{Tr}_{\overline B}\!\left(P_{\mathcal C_n}\right),
\]
which is independent of the input. Thus, the subset \(B\) is
forbidden.

Conversely, if \(B\) is forbidden, the channel accessible to \(B\)
maps the difference of any two input states to zero. Such differences
span the traceless input operators over \(\mathbb C\) and thus 
for every \((a,b)\neq(0,0)\),
\[
\operatorname{Tr}_{\overline B}\!\left(
\overline W(a,b)P_{\mathcal C_n}
\right)
=
\operatorname{Tr}_{\overline B}\!\left(
V_nW(a,b)V_n^\dagger
\right)
=0.
\]
By the linear independence established above, no
summand \(\overline W(a,b)g\) can be supported
entirely on \(B\). This proves the characterization of forbidden subsystems.

In order to characterize authorized subsystems, we introduce a reference
ququart $R$ and set
\[
\ket{\Omega}_{R\mathbf Q_n}
\triangleq
(I_R\otimes V_n)\ket{\Phi_4}_{RA}.
\]
This state is pure because \(V_n\) is an isometry,
and \(\Omega_R=I_R/4\). For the complementary
subsystems \(B\) and \(\overline B\) of
\(\mathbf Q_n\), purity gives
\[
S(RB)_\Omega=S(\overline B)_\Omega,
\qquad
S(R\overline B)_\Omega=S(B)_\Omega.
\]
Hence
\[
I(R:B)_\Omega+I(R:\overline B)_\Omega
=2S(R)_\Omega=4.
\]
By Lemma~\ref{lem:reference-criterion}, the subset \(B\) is
authorized if and only if \(I(R:B)_\Omega=4\).
The identity above makes this equivalent to
\(I(R:\overline B)_\Omega=0\), which means that
\(\overline B\) is forbidden.
Applying the characterization of forbidden subsystems to
$\overline{B}$ gives the equivalent logical-support condition.
\end{proof}

\paragraph{Logical Pauli Representatives and Their Support}

In order to apply the logical-support criterion in the next
three proofs, we record the local Pauli labels of
a general representative. Throughout these proofs,
complements are taken in the full register set
\(\mathbf Q_n\). Thus, when \(B\subseteq\mathcal R_n\),
its complement also contains \(A\).

For \(a,b\in\mathbb F_4\) and
\(\mathbf u,\mathbf v\in\mathbb F_4^n\), we define
\begin{equation}
\widetilde X(a,\mathbf u)
\triangleq 
X_{AS}\left(M_n\binom{a}{\mathbf u}\right)
\otimes
\bigotimes_{i=1}^{n}X_{N_i}(u_i),
\label{eq:f4-x-component}
\end{equation}
and
\begin{equation}
\widetilde Z(b,\mathbf v)
\triangleq 
Z_{AS}\left(M_n^{-1}\binom{b}{\mathbf v}\right)
\otimes
\bigotimes_{i=1}^{n}Z_{N_i}(v_i).
\label{eq:f4-z-component}
\end{equation}
We write
\begin{equation}
\widetilde W(a,b;\mathbf u,\mathbf v)
\triangleq 
\widetilde X(a,\mathbf u)\widetilde Z(b,\mathbf v).
\label{eq:f4-general-representative}
\end{equation}
By Lemma~\ref{lem:f4-stabilizer}, the Pauli representatives satisfy
\[
\widetilde X(a,\mathbf u)
=\overline X(a)\prod_{i=1}^{n}G_i^X(u_i),
\qquad
\widetilde Z(b,\mathbf v)
=\overline Z(b)\prod_{i=1}^{n}G_i^Z(v_i).
\]
Thus, as \(\mathbf u\) and \(\mathbf v\) vary,
the operator \(\widetilde W(a,b;\mathbf u,\mathbf v)\) runs
through all Pauli representatives whose action on
the code is \(W(a,b)=X(a)Z(b)\).

A local operator \(X(a')Z(b')\) is proportional to
the identity only when \(a'=b'=0\). Therefore,
\begin{equation}
\operatorname{supp}
\bigl(\widetilde W(a,b;\mathbf u,\mathbf v)\bigr)
=
\operatorname{supp}\bigl(\widetilde X(a,\mathbf u)\bigr)
\cup
\operatorname{supp}\bigl(\widetilde Z(b,\mathbf v)\bigr).
\label{eq:f4-support-decomposition}
\end{equation}
In particular, a representative is supported
entirely on a subsystem if and only if both its
\(X\)- and \(Z\)-labels vanish outside that subsystem.
Allowing both components includes representatives
of a logical \(X\) with a \(Z\)-type stabilizer
factor, and likewise for a logical \(Z\).

We set
\[
T_X\triangleq  a+\sum_{i=1}^{n}u_i,
\qquad
T_Z\triangleq  b+\sum_{i=1}^{n}v_i.
\]
Because \(M_n=I_m+\omega \Xi_m\) and
\(M_n^{-1}=I_m+\eta_m\Xi_m\),
\begin{equation}
M_n\binom{a}{\mathbf u}
=
\binom{a}{\mathbf u}+\omega T_X\mathbf 1_m,
\label{eq:f4-x-components}
\end{equation}
and
\begin{equation}
M_n^{-1}\binom{b}{\mathbf v}
=
\binom{b}{\mathbf v}+\eta_mT_Z\mathbf 1_m.
\label{eq:f4-z-components}
\end{equation}
The local labels of
\(\widetilde W(a,b;\mathbf u,\mathbf v)\)
are therefore
\[
\renewcommand{\arraystretch}{1.2}
\begin{array}{c|cc}
\text{Register} & X\text{-label} & Z\text{-label}\\
\hline
A   & a+\omega T_X   & b+\eta_mT_Z\\
S_i & u_i+\omega T_X & v_i+\eta_mT_Z\\
N_i & u_i            & v_i
\end{array}
\]

\subsection{Proof of Lemma~\ref{lem:f4-zero-profile}}
\label{app:proof-of-lem-f4-zero-profile}

\begin{proof}
We examine a subset \(B\subseteq\mathcal{R}_n\) that contains neither
\(S_i\) nor \(N_i\) for an index \(i\in[n]\).
For any representative \(\widetilde{W}(a,b;\mathbf{u},\mathbf{v})\)
supported entirely on \(B\), both local labels vanish on \(N_i\) and \(S_i\). Hence
\[
u_i=v_i=0,
\qquad
u_i+\omega T_X=0,
\qquad
v_i+\eta_mT_Z=0.
\]
Because \(\omega\) and \(\eta_m\) are nonzero,
these equations give \(T_X=T_Z=0\).
Moreover, the register \(A\notin B\) and thus
\[
a+\omega T_X=0,
\qquad
b+\eta_mT_Z=0.
\]
It follows that \(a=b=0\). Every representative
supported entirely on \(B\) therefore has trivial
logical action. By Lemma~\ref{lem:logical-support},
the subset \(B\) is forbidden.
\end{proof}

\subsection{Proof of Lemma~\ref{lem:f4-one-per-pair}}
\label{app:proof-of-lem-f4-one-per-pair}

\begin{proof}
We fix a subset \(B\subseteq\mathcal{R}_n\) containing exactly one
share from each pair and write
\[
\mathcal I_N\triangleq \{i:N_i\in B\},
\qquad
r\triangleq |\mathcal I_N|.
\]
We examine an arbitrary representative
\(\widetilde{W}(a,b;\mathbf{u},\mathbf{v})\) supported entirely on \(B\).
Because \(A\notin B\), its local labels satisfy
\[
a+\omega T_X=0,
\qquad
b+\eta_mT_Z=0,
\]
and therefore
\[
T_X=\omega^{-1}a,
\qquad
T_Z=\eta_m^{-1}b.
\]

For \(i\notin\mathcal I_N\), the missing noise
register requires \(u_i=v_i=0\).
For \(i\in\mathcal I_N\), the missing signal
register instead requires
\[
u_i=\omega T_X=a,
\qquad
v_i=\eta_mT_Z=b.
\]
The integer $r$ is interpreted as a field coefficient and 
thus $1+r\in\mathbb{F}_2$.
Consequently, the sums $T_X$ and $T_Z$ satisfy
\[
T_X = a+\sum_{i=1}^{n}u_i = (1+r)a,
\qquad
T_Z = b+\sum_{i=1}^{n}v_i = (1+r)b.
\]
Combining the two expressions for each of
\(T_X\) and \(T_Z\) gives
\[
\bigl(\omega^{-1}-(1+r)\bigr)a=0,
\qquad
\bigl(\eta_m^{-1}-(1+r)\bigr)b=0.
\]
However,
\[
\omega^{-1}=\omega^2,
\qquad
\eta_m^{-1}\in\{\omega,\omega^2\},
\]
and neither \(\omega\) nor \(\omega^2\) belongs to
\(\mathbb F_2\). Both coefficients are therefore
nonzero, forcing \(a=b=0\).
Thus no nontrivial logical Pauli representative
is supported entirely on \(B\), and
Lemma~\ref{lem:logical-support} implies that
\(B\) is forbidden.
\end{proof}

\subsection{Proof of Lemma~\ref{lem:f4-minimal-authorized}}
\label{app:proof-of-lem-f4-minimal-authorized}

\begin{proof}
We prove recovery by showing that the complement
of \(B\) is forbidden.
By hypothesis, the subset \(B\) contains both \(S_i\) and \(N_i\)
for an index \(i\in[n]\) and exactly one share from every other pair.
We define its complement in the full register set by
\[
\overline{B}\triangleq \mathbf{Q}_n\setminus B.
\]
Then \(\overline{B}\) contains \(A\), misses the entire \(i\)-th pair,
and contains exactly one share from each remaining pair.
We examine an arbitrary representative
\(\widetilde{W}(a,b;\mathbf{u},\mathbf{v})\) supported entirely on
\(\overline{B}\).
The missing registers \(N_i\) and \(S_i\) give
\[
u_i=v_i=0,
\qquad
u_i+\omega T_X=0,
\qquad
v_i+\eta_mT_Z=0,
\]
and hence \(T_X=T_Z=0\).

For each \(j\neq i\), one of \(S_j,N_j\) is absent
from \(\overline{B}\). If \(N_j\notin \overline{B}\), then \(u_j=v_j=0\).
If \(S_j\notin \overline{B}\), its vanishing local labels give
\[
u_j+\omega T_X=0,
\qquad
v_j+\eta_mT_Z=0,
\]
which again implies \(u_j=v_j=0\).
Thus all \(u_j\) and \(v_j\) vanish, and the
definitions of \(T_X\) and \(T_Z\) yield
\[
a=T_X-\sum_{j=1}^{n}u_j=0,
\qquad
b=T_Z-\sum_{j=1}^{n}v_j=0.
\]
Therefore, the complementary subsystem \(\overline{B}\) supports no nontrivial logical
Pauli representative and is forbidden.
Lemma~\ref{lem:logical-support} then implies that
its complement \(B\) is authorized.

We verify the explicit decoder on the matrix units
$|s\rangle\langle t|$ with $s,t\in\mathbb F_4$.
By relabeling the pairs, we may take
\[
B=(S_1,N_1,S_2,\ldots,S_{k+1},N_{k+2},\ldots,N_n).
\]
Taking the partial trace over $\overline{B}=\mathbf{Q}_n\setminus B$ gives
\[
\begin{aligned}
\mathcal N_B(|s\rangle\langle t|)
&=\operatorname{Tr}_{\overline{B}}
  \bigl(|s_L\rangle\langle t_L|\bigr)\\
&=\frac{1}{4^n}
\sum_{\substack{
\mathbf x,\mathbf y\in\mathbb F_4^n\\
s+\omega T=t+\omega T'\\
x_j=y_j\ (2\le j\le k+1)\\
x_j+\omega T=y_j+\omega T'\ (k+2\le j\le n)
}}
\Bigl(
|x_1+\omega T,x_1\rangle
\langle y_1+\omega T',y_1|_{S_1N_1}\\
&\qquad\otimes
\bigotimes_{j=2}^{k+1}
|x_j+\omega T\rangle
\langle y_j+\omega T'|_{S_j}\\
&\qquad\otimes
\bigotimes_{j=k+2}^{n}
|x_j\rangle\langle y_j|_{N_j}
\Bigr),
\end{aligned}
\]
where
\[
T\triangleq s+\sum_{j=1}^n x_j,\qquad
T'\triangleq t+\sum_{j=1}^n y_j.
\]
We set $\delta\triangleq s-t$.
Because the field has characteristic two, these conditions give
\[
T-T'=\omega^2\delta,\qquad
x_1-y_1=(\omega^2+n-k)\delta=\beta^2\delta,
\]
and $x_j-y_j$ is zero for $2\le j\le k+1$ and
$\delta$ for $k+2\le j\le n$.
For each $\mathbf x$, they determine a unique $\mathbf y$.
The retained ket and bra labels therefore differ by
\[
\delta(\beta,\beta^2,1,\ldots,1)^{\mathsf T}.
\]

The first row of $L_{n,k}$ maps the retained ket label to
\[
\begin{aligned}
&\alpha(x_1+\omega T)+(\alpha+1)x_1
  +\sum_{j=2}^n x_j+k\omega T\\
&\qquad=
\sum_{j=1}^n x_j+\omega(\alpha+k)T
=
\sum_{j=1}^n x_j+T=s,
\end{aligned}
\]
where $\alpha+k=\omega^2$.
The corresponding bra label is $t$.
Moreover, using $\beta^2+\beta=1$, $\beta^3=1$,
and $\alpha+n-1=\beta$, we obtain
\[
L_{n,k}
\begin{pmatrix}
\beta\\ \beta^2\\ \mathbf1_{n-1}
\end{pmatrix}
=
\begin{pmatrix}
\alpha+\beta^2+n-1\\
0\\
\mathbf0_{n-1}
\end{pmatrix}
=
\begin{pmatrix}
1\\0\\\mathbf0_{n-1}
\end{pmatrix}.
\]
Thus every surviving term is mapped to
$|s,\mathbf r\rangle\langle t,\mathbf r|$, where the same vector \(\mathbf r\in\mathbb F_4^n\) labels the remaining \(n\) registers in the ket and the bra.

Finally,
\[
\det L_{n,k}
=
\alpha+(n-1)\beta^2+\beta(\alpha+1)
=
\beta^2\ne0.
\]
Therefore, the decoding operator $U_B$ permutes the computational basis.
For fixed $s$, the invertible matrix $L_{n,k}$ maps the $4^n$ distinct
retained basis labels indexed by $\mathbf{x}$ to distinct tuples
$(s,\mathbf r)$. Each $\mathbf r\in\mathbb F_4^n$ therefore occurs
exactly once, and we may sum over $\mathbf r$ in place of $\mathbf{x}$.
Thus, we have
\[
\begin{aligned}
U_B\mathcal N_B(|s\rangle\langle t|)U_B^\dagger
&=
\frac1{4^n}
\sum_{\mathbf r\in\mathbb F_4^n}
|s,\mathbf r\rangle\langle t,\mathbf r|\\
&=
|s\rangle\langle t|\otimes\frac{I_{4^n}}{4^n}.
\end{aligned}
\]
By linearity, this proves
Eq.~\eqref{eq:decoder-factorization} for every input state.
\end{proof}

\subsection{Proof of Lemma~\ref{lem:f4-two-qubit-realization}}
\label{app:proof-of-lem-f4-two-qubit-realization}

\begin{proof}
For $a=a_1+a_2\omega$, $b=b_1+b_2\omega$, and
$x=x_1+x_2\omega$, with all coordinates in $\mathbb{F}_2$,
addition in $\mathbb{F}_4$ acts componentwise, and
\[
\operatorname{tr}_{4/2}(bx)
= b_2x_1+(b_1+b_2)x_2.
\]
The definitions of $X(a)$, $Z(b)$, and $J$ therefore give
\[
JX(a)J^\dagger = X^{a_1}\otimes X^{a_2},
\qquad
JZ(b)J^\dagger = Z^{b_2}\otimes Z^{b_1+b_2},
\]
where $X$ and $Z$ on the right are the usual
single-qubit Pauli matrices.
Hence
\[
J^{\otimes(2n+1)}
\mathcal S_n
\bigl(J^\dagger\bigr)^{\otimes(2n+1)}
\]
is an Abelian subgroup of the binary Pauli group
with no nontrivial scalar element.
Its common \(+1\)-eigenspace is
\[
J^{\otimes(2n+1)}\mathcal C_n.
\]
Unitary conjugation preserves dimension and thus this
is a four-dimensional binary stabilizer code on
\(4n+2\) physical qubits.
The corresponding encoding isometry is
\[
\widehat V_n
\triangleq 
J^{\otimes(2n+1)}V_nJ^\dagger,
\]
which encodes an arbitrary two-qubit input state
into this code space.

For a subset \(B\) of ququart registers, we write
\(J_B\triangleq \bigotimes_{j\in B}J_j\).
After applying \(J\) to every register, the reduced
state on \(B\) becomes
\[
\widehat\rho_B=J_B\rho_BJ_B^\dagger.
\]
This invertible local change of representation
preserves input independence.
It also preserves exact recovery. If
\(\mathcal D_B\) decodes the input ququart from
\(B\), then
\[
\widehat{\mathcal D}_B(\sigma_B)
\triangleq 
J\mathcal D_B\!\left(J_B^\dagger\sigma_BJ_B\right)J^\dagger
\]
decodes the corresponding two-qubit input.
The reverse implication follows by conjugating
with the inverse transformations.
Thus the access structure is unchanged for
subsets of complete two-qubit blocks.
\end{proof}

\subsection{Code Distance}
\label{app:f4-code-distance}

\begin{proof}[Proof of the distance statements in
Theorem~\ref{thm:f4-perfect-construction}]
We use \(d^{(4)}\) to denote the ququart distance of the full code on
\[
\mathbf Q_n=\{A,S_1,N_1,\ldots,S_n,N_n\}.
\]
In particular, the output register \(A\) is included.

We first obtain an upper bound from the secrecy property.
For any \(i\in[n]\), we set
\[
\overline{F}_i\triangleq\{A,S_i,N_i\},
\qquad
F_i\triangleq\mathbf Q_n\setminus \overline{F}_i
=\mathcal R_n\setminus\{S_i,N_i\}.
\]
The subset \(F_i\) misses the entire \(i\)-th pair
and is forbidden by
Lemma~\ref{lem:f4-zero-profile}.
Because the full encoding is isometric,
Lemma~\ref{lem:logical-support} implies that its
complement \(\overline{F}_i\) is authorized.
An authorized subsystem is not forbidden.
Therefore, the same lemma implies that \(\overline{F}_i\) supports a
nontrivial logical Pauli representative. Because \(\overline{F}_i\)
contains three registers, the ququart distance satisfies
\[
d^{(4)}\leq3.
\]

In order to prove the lower bound, we characterize all Pauli
operators with nontrivial logical action.
We use \(XZ\) order throughout. The relation
\[
Z(t)X(s)
=(-1)^{\operatorname{tr}_{4/2}(ts)}X(s)Z(t)
\]
shows that changing \(ZX\) to \(XZ\) only introduces
a scalar sign. All such signs are absorbed into an
overall phase \(\xi\in\{1,-1\}\), which does not
change the support or the weight.
Thus every Pauli operator can be written as
\[
P=\xi X_{AS}(\mathbf p)Z_{AS}(\mathbf q)
\prod_{i=1}^{n}X_{N_i}(u_i)Z_{N_i}(v_i),
\]
where \(\mathbf p,\mathbf q\in\mathbb F_4^{n+1}\)
and \(\mathbf u,\mathbf v\in\mathbb F_4^n\).
This form includes operators with both \(X\) and \(Z\)
components on the same register.

Within the Pauli group, membership in
\(N(\mathcal S_n)\) is equivalent to
commutation with every stabilizer generator.
Indeed, Pauli conjugation sends each
\(g\in\mathcal S_n\) to \(g\) or \(-g\), and
\(-g\notin\mathcal S_n\) because
\(-I\notin\mathcal S_n\).
Commutation with \(G_i^Z(t)\) and \(G_i^X(t)\),
respectively, requires
\[
\begin{aligned}
\operatorname{tr}_{4/2}
\!\left[t\bigl((M_n^{-1}\mathbf p)_i+u_i\bigr)\right]
&=0,\\
\operatorname{tr}_{4/2}
\!\left[t\bigl((M_n\mathbf q)_i+v_i\bigr)\right]
&=0,
\end{aligned}
\qquad t\in\{1,\omega\},\quad i\in[n].
\]
In order to interpret these conditions, we write
\(r=x+y\omega\), with \(x,y\in\mathbb F_2\).
Because \(\omega^2=\omega+1\),
\[
\operatorname{tr}_{4/2}(r)=y,
\qquad
\operatorname{tr}_{4/2}(\omega r)=x+y.
\]
Both traces vanish if and only if \(r=0\).
Consequently,
\[
(M_n^{-1}\mathbf p)_i=u_i,
\qquad
(M_n\mathbf q)_i=v_i
,\qquad i\in[n].
\]
We define the unrestricted zeroth coordinates by
\[
a\triangleq (M_n^{-1}\mathbf p)_0,
\qquad
b\triangleq (M_n\mathbf q)_0.
\]
Then
\[
M_n^{-1}\mathbf p=\binom{a}{\mathbf u},
\qquad
M_n\mathbf q=\binom{b}{\mathbf v},
\]
and hence
\[
\mathbf p=M_n\binom{a}{\mathbf u},
\qquad
\mathbf q=M_n^{-1}\binom{b}{\mathbf v}.
\]
We substitute these expressions for $\mathbf{p}$ and $\mathbf{q}$
into $P$. The definitions of $\widetilde X$ and $\widetilde Z$ in
Eqs.~\eqref{eq:f4-x-component} and~\eqref{eq:f4-z-component},
respectively, then give
\[
P=\xi\widetilde X(a,\mathbf{u})\widetilde Z(b,\mathbf{v}).
\]
The stabilizer factors act as the identity on the code space,
and thus $P$ acts on the encoded ququart as $\xi X(a)Z(b)$.
It is proportional to a stabilizer element exactly
when \(a=b=0\). Accordingly, the distance is minimized
only over representatives with
\[
(a,b)\neq(0,0).
\]

We now bound the weight of these representatives.
We first examine the case \(a\ne 0\) and recall
\[
T_X=a+\sum_{i=1}^{n}u_i.
\]
Using \(M_n=I_m+\omega \Xi_m\), the \(X\) labels on
\(A,S_i,N_i\) are, respectively,
\[
a+\omega T_X,\qquad u_i+\omega T_X,\qquad u_i.
\]
If \(T_X=0\), the label on \(A\) is nonzero, and
\(\sum_i u_i=a\neq0\) implies that at least one \(u_i\neq0\).
Both \(S_i\) and \(N_i\) then also have nonzero
labels. The weight is therefore at least three.

If \(T_X\neq0\), the two labels in each pair cannot
both vanish and thus every pair contributes at least one
register to the support. If the operator also acts 
nontrivially on $A$, its weight is at least $n+1$. Otherwise, the $X$-label on $A$ vanishes, which implies
$a=\omega T_X$. If the operator acted nontrivially on exactly one register in each
pair \((S_i,N_i)\), we would have
\[
u_i\in\{0,\omega T_X\}\quad\text{for every }i,
\qquad
\sum_i u_i\in\{0,\omega T_X\},
\]
where the second inclusion follows from characteristic
two. It would follow that
\[
T_X=a+\sum_i u_i\in\{0,\omega T_X\},
\]
which is impossible because \(T_X\neq0\) and
\(\omega\neq1\). Thus at least one pair contributes
both registers, again giving weight at least \(n+1\).
In either case,
\[
\operatorname{wt}\bigl(\widetilde X(a,\mathbf u)\bigr)
\geq\min\{3,n+1\}
\qquad\text{if }a\neq0.
\]

If \(b\neq0\), we recall \(T_Z=b+\sum_i v_i\).
Because \(M_n^{-1}=I_m+\eta_m\Xi_m\), the
\(Z\) labels on \(A,S_i,N_i\) are
\[
b+\eta_mT_Z,\qquad v_i+\eta_mT_Z,\qquad v_i.
\]
The same weight argument applies with
\((a,\mathbf u,T_X,\omega)\) replaced by
\((b,\mathbf v,T_Z,\eta_m)\), because
\(\eta_m\in\{\omega,\omega^2\}\) is neither zero nor one.
Hence
\[
\operatorname{wt}\bigl(\widetilde Z(b,\mathbf v)\bigr)
\geq\min\{3,n+1\}
\qquad\text{if }b\neq0.
\]

By Eq.~\eqref{eq:f4-support-decomposition}, the support of $P$ is the
union of the supports of its $X$ and $Z$ components.
Because \((a,b)\neq(0,0)\), at least one of the two
weight bounds applies, giving
\[
d^{(4)}\geq\min\{3,n+1\}.
\]
Together with \(d^{(4)}\leq3\), this proves \(d^{(4)}=3\)
for every \(n\geq2\).
For \(n=1\), the nontrivial logical operator
\[
\overline X(\omega^2)=X_A(\omega)X_{S_1}(1)
\]
has weight two. Thus \(d^{(4)}=2\) in this case, and
\[
d^{(4)}=d_n=\min\{3,n+1\}.
\]

Finally, we use \(d^{(2)}\) to denote the distance of the binary code
obtained by applying \(J\) to every register.
This conjugation gives a bijection between ququart
and binary Pauli operators up to scalar phase, and
preserves stabilizers and nontrivial logical action.
A binary Pauli acts on at least one physical qubit
in each block in its support. Hence
\[
d^{(2)}\geq d^{(4)}.
\]
In order to obtain the matching upper bound for \(n\geq2\),
we use
\[
M_n(\mathbf e_0+\mathbf e_i)
=\mathbf e_0+\mathbf e_i
\]
to construct the nontrivial logical representative
\[
\overline X(1)G_i^X(1)
=X_A(1)X_{S_i}(1)X_{N_i}(1).
\]
Because \(JX(1)J^\dagger=X\otimes I\), its binary
image acts on exactly three physical qubits.
For \(n=1\), the weight-two representative above also
has binary weight two, because
\[
JX(\omega)J^\dagger=I\otimes X,
\qquad
JX(1)J^\dagger=X\otimes I.
\]
Thus \(d^{(2)}=d^{(4)}=d_n\), proving both distance claims.
\end{proof}

\section{Proof of the Qutrit Access-Structure Theorem}
\label{app:qutrit-proof}

We prove Theorem~\ref{thm:qutrit-construction} by establishing unitarity of the qutrit encoder, 
verifying the secrecy conditions, and constructing an 
explicit unitary decoder for each minimal authorized subset.
All arithmetic in the Weyl labels and in the exponents
of \(\zeta\) is modulo three.
We set
\[
\zeta\triangleq  e^{2\pi\iota/3},
\qquad
W_{ab}\triangleq  X^aZ^b,
\qquad a,b\in\mathbb Z_3.
\]
We use the identities
\[
W_{ab}W_{a'b'}=\zeta^{ba'}W_{a+a',b+b'},
\qquad
W_{ab}^{\dagger}=\zeta^{ab}W_{-a,-b},
\qquad
\sum_{a=0}^{2}\zeta^{ra}=3\delta_{r,0},\qquad r\in \mathbb Z_3.
\]
Throughout this appendix, we use \(U_{\mathrm{enc}}\) to denote the
qutrit encoder \(U_{\mathrm{enc},3}^{(n)}\). The encoder and its
parameters satisfy
\[
m=n+1,
\qquad
\gamma_{ab}=\zeta^{a^2+b^2-mab},
\qquad
U_{\mathrm{enc}}
=
\frac{1}{3}\sum_{a,b=0}^{2}
\gamma_{ab}W_{ab}^{\otimes m}.
\]

\subsection{Unitarity}

Expanding the product and collecting the coefficient
of \(W_{ij}^{\otimes m}\) gives
\[
U_{\mathrm{enc}}U_{\mathrm{enc}}^\dagger
=
\sum_{i,j=0}^{2}\lambda_{ij}W_{ij}^{\otimes m}.
\]
Because $-2\equiv 1\pmod{3}$, the coefficient of $a'$ in the exponent
simplifies from $2i-2mj$ to $2i+mj$. We therefore obtain
\[
\begin{aligned}
\lambda_{ij}
&=
\frac{1}{9}
\sum_{a',b'=0}^{2}
\gamma_{a'+i,b'+j}\overline{\gamma_{a'b'}}
\zeta^{-ma'j}\\
&=
\frac{\zeta^{i^2+j^2-mij}}{9}
\left(\sum_{a'=0}^{2}\zeta^{(2i+mj)a'}\right)
\left(\sum_{b'=0}^{2}\zeta^{(2j-mi)b'}\right)\\
&=
\zeta^{i^2+j^2-mij}
\delta_{2i+mj,0}\delta_{2j-mi,0}.
\end{aligned}
\]
The two delta conditions form a linear system with
coefficient matrix
\[
\begin{pmatrix}
2&m\\
-m&2
\end{pmatrix}.
\]
Its determinant is \(1+m^2\neq0\) in \(\mathbb Z_3\),
because every square in \(\mathbb Z_3\) is either \(0\)
or \(1\). Thus the only solution is \(i=j=0\), and
\[
\lambda_{ij}=\delta_{i,0}\delta_{j,0}.
\]
It follows that
\(U_{\mathrm{enc}}U_{\mathrm{enc}}^\dagger=I\) and thus 
\(U_{\mathrm{enc}}\) is unitary.

\subsection{Secrecy with One Share from Each Pair}

For each signal--noise pair, we write
\[
\ket{\Phi_3}_{SN}
=
\frac{1}{\sqrt3}\sum_{x=0}^{2}\ket{x}_S\ket{x}_N,
\qquad
\ket{\Phi_{ab}}_{SN}
\triangleq
(W_{ab}\otimes I)\ket{\Phi_3}_{SN}.
\]
For an arbitrary input state \(\rho_A\), the complete
encoded state is
\begin{equation}
\begin{aligned}
\rho_{\mathrm{enc}}(\rho_A)
=
\frac{1}{9}\sum_{a,b,a',b'=0}^{2}
&\gamma_{ab}\overline{\gamma_{a'b'}}\,
W_{ab}\rho_AW_{a'b'}^{\dagger}\\
&\otimes
\bigotimes_{l=1}^{n}
\ket{\Phi_{ab}}\!\bra{\Phi_{a'b'}}_{S_lN_l}.
\end{aligned}
\label{eq:app-qutrit-encoded-state}
\end{equation}
The Bell-state cross terms satisfy
\[
\begin{aligned}
\operatorname{Tr}_{N}
\left(\ket{\Phi_{ab}}\!\bra{\Phi_{a'b'}}\right)
&=\frac{1}{3}W_{ab}W_{a'b'}^{\dagger},\\
\operatorname{Tr}_{S}
\left(\ket{\Phi_{ab}}\!\bra{\Phi_{a'b'}}\right)
&=\frac{1}{3}
\left(W_{a'b'}^{\dagger}W_{ab}\right)^{\mathsf T}.
\end{aligned}
\]

We set \(a'=a+i\) and \(b'=b+j\). Because
\[
W_{a+i,b+j}^{\dagger}W_{ab}
=
\zeta^{i(b+j)}W_{-i,-j},
\]
tracing out \(A\) gives
\begin{equation}
\begin{aligned}
\operatorname{Tr}_A
\left(\rho_{\mathrm{enc}}(\rho_A)\right)
=
\frac{1}{9}\sum_{a,b,i,j=0}^{2}
&\gamma_{ab}\overline{\gamma_{a+i,b+j}}\,
\zeta^{i(b+j)}
\operatorname{Tr}(W_{-i,-j}\rho_A)\\
&\times
\bigotimes_{l=1}^{n}
\ket{\Phi_{ab}}\!\bra{\Phi_{a+i,b+j}}_{S_lN_l}.
\end{aligned}
\label{eq:app-qutrit-trace-input}
\end{equation}

For $0\le p\le n$, we obtain the reduced state on $B_{n,p}$ by
tracing out $N_1,\ldots,N_p$ and $S_{p+1},\ldots,S_n$.
The Bell-state cross terms then reduce to
\[
\begin{aligned}
\operatorname{Tr}_{N}
\left(\ket{\Phi_{ab}}\!\bra{\Phi_{a+i,b+j}}\right)
&=
\frac{\zeta^{j(a+i)}}{3}W_{-i,-j},\\
\operatorname{Tr}_{S}
\left(\ket{\Phi_{ab}}\!\bra{\Phi_{a+i,b+j}}\right)
&=
\frac{\zeta^{ib}}{3}W_{i,-j}.
\end{aligned}
\]
Combining these expressions with
Eq.~\eqref{eq:app-qutrit-trace-input} and using
\(m=n+1\), we define
\begin{equation}
\Gamma_{ij}^{(m,p)}
\triangleq 
\sum_{a,b=0}^{2}
\gamma_{ab}\overline{\gamma_{a+i,b+j}}\,
\zeta^{pj(a+i)+(m-p)ib}.
\label{eq:app-qutrit-leakage-sum}
\end{equation}
The reduced state is then
\begin{equation}
\begin{aligned}
\rho_{B_{n,p}}(\rho_A)
=
\frac{1}{3^{n+2}}\sum_{i,j=0}^{2}
&\zeta^{ij}\Gamma_{ij}^{(m,p)}
\operatorname{Tr}(W_{-i,-j}\rho_A)\\
&\times
W_{-i,-j}^{\otimes p}
\otimes W_{i,-j}^{\otimes(n-p)}.
\end{aligned}
\label{eq:app-qutrit-aligned-reduced-state}
\end{equation}
It therefore suffices to show that
\(\Gamma_{ij}^{(m,p)}=0\) whenever \((i,j)\neq(0,0)\).

Substituting the quadratic phases into
Eq.~\eqref{eq:app-qutrit-leakage-sum} and collecting
the terms in \(a\) and \(b\) yields
\begin{equation}
\begin{aligned}
\Gamma_{ij}^{(m,p)}
&=
\zeta^{(m+p)ij-i^2-j^2}\\
&\quad\times
\left(\sum_{a=0}^{2}
\zeta^{[(m+p)j-2i]a}\right)
\left(\sum_{b=0}^{2}
\zeta^{[2(m+p)i-2j]b}\right),
\end{aligned}
\label{eq:app-qutrit-leakage-factorization}
\end{equation}
where we used \(2m-p=2(m+p)\) in \(\mathbb Z_3\).
Character orthogonality gives
\[
\Gamma_{ij}^{(m,p)}
=
9\zeta^{(m+p)ij-i^2-j^2}
\delta_{(m+p)j-2i,0}
\delta_{2(m+p)i-2j,0}.
\]
The coefficient matrix of the two delta conditions is
\[
\begin{pmatrix}
-2&m+p\\
2(m+p)&-2
\end{pmatrix},
\]
whose determinant is
\(1+(m+p)^2\neq0\) in \(\mathbb Z_3\).
Thus only \(i=j=0\) contributes, and
\[
\Gamma_{ij}^{(m,p)}
=
9\delta_{i,0}\delta_{j,0}.
\]
Using \(\operatorname{Tr}(\rho_A)=1\) in
Eq.~\eqref{eq:app-qutrit-aligned-reduced-state},
we obtain
\begin{equation}
\rho_{B_{n,p}}(\rho_A)
=
\frac{I_{B_{n,p}}}{3^n}.
\label{eq:app-qutrit-aligned-maximally-mixed}
\end{equation}
Hence every subset containing exactly one share
from each signal--noise pair is forbidden for every \(n\geq1\).

\subsection{Exact Recovery}
\label{app:qutrit-recovery}

We first examine the minimal authorized subset
\(\{S_1,N_1,N_2,\ldots,N_n\}\). With
\[
R\triangleq
\begin{pmatrix}
1&0&0\\
0&0&1\\
0&1&0
\end{pmatrix},
\]
we define the decoding operator by
\[
U_{\rm dec}
\triangleq
R_{S_1}
\sum_{e,f=0}^{2}
\zeta^{ef}\overline{\gamma_{ef}}
\bigl(|\Phi_{ef}\rangle\langle\Phi_{ef}|\bigr)_{S_1N_1}
\otimes
\bigotimes_{l=2}^{n}
(\overline{W_{ef}})_{N_l}.
\]
Because the Bell states form an orthonormal basis, each coefficient
$|\gamma_{ef}|=1$, and each operator $\overline{W_{ef}}$ is unitary,
the sum is unitary. Hence $U_{\rm dec}$ is also unitary.

Using
\[
\langle\Phi_{ef}|\Phi_{ab}\rangle
=\delta_{e,a}\delta_{f,b},
\qquad
(I\otimes\overline{W_{ab}})|\Phi_{ab}\rangle
=|\Phi_3\rangle,
\]
we apply $U_{\mathrm{dec}}$ to the subsystem
$B_1=\{S_1,N_1,\ldots,N_n\}$ of the encoded state
$\rho_{\mathrm{enc}}(\rho_A)$ in Eq.~\eqref{eq:app-qutrit-encoded-state}.
Tracing out all registers except $S_1$ and $N_1$ gives
\[
\begin{aligned}
\frac{1}{9}\sum_{a,b,a',b'=0}^{2}
&\zeta^{ab-a'b'}
\operatorname{Tr}(W_{ab}\rho_A W_{a'b'}^{\dagger})\\
&\times
R_{S_1}
\bigl(|\Phi_{ab}\rangle\langle\Phi_{a'b'}|\bigr)_{S_1N_1}
R_{S_1}^{\dagger}.
\end{aligned}
\]
Here the factors $\gamma_{ab}$ and
$\overline{\gamma_{a'b'}}$ cancel against the corresponding
decoder coefficients.
We use the identities
\[
R W_{-i,-j}R^{\dagger}
=
(RX^{-i}R^{\dagger})(RZ^{-j}R^{\dagger})
=
X^iZ^j
=
W_{ij},
\]
and
\[
W_{ij}^{\dagger}=\zeta^{ij}W_{-i,-j}.
\]
Tracing out $N_1$ and setting $a'=a+i$, $b'=b+j$,
we obtain the following state on $S_1$.
\[
\begin{aligned}
&\frac{1}{27}\sum_{a,b,a',b'=0}^{2}
\zeta^{ab-a'b'}
\operatorname{Tr}(W_{ab}\rho_A W_{a'b'}^{\dagger})
R W_{ab}W_{a'b'}^{\dagger}R^{\dagger}\\
&=
\frac{1}{27}\sum_{a,b,i,j=0}^{2}
\zeta^{ab-(a+i)(b+j)}
\operatorname{Tr}
\bigl(\zeta^{i(b+j)}W_{-i,-j}\rho_A\bigr)
R\bigl(\zeta^{j(a+i)}W_{-i,-j}\bigr)R^{\dagger}\\
&=
\frac{1}{27}\sum_{a,b,i,j=0}^{2}
\zeta^{ab-(a+i)(b+j)+i(b+j)+j(a+i)}
\operatorname{Tr}(W_{-i,-j}\rho_A)
R W_{-i,-j}R^{\dagger}\\
&=
\frac{1}{27}\sum_{a,b,i,j=0}^{2}
\zeta^{ij}\operatorname{Tr}(W_{-i,-j}\rho_A)W_{ij}\\
&=
\frac{9}{27}\sum_{i,j=0}^{2}
\zeta^{ij}\operatorname{Tr}(W_{-i,-j}\rho_A)W_{ij}\\
&=
\frac{1}{3}\sum_{i,j=0}^{2}
\operatorname{Tr}(W_{ij}^{\dagger}\rho_A)W_{ij}\\
&=\rho_A.
\end{aligned}
\]

For any other minimal authorized subset, we relabel its
complete pair as $S_1N_1$.
For each remaining pair \((S_l,N_l)\) whose signal share
is retained, we replace the decoder factor \((\overline{W_{ef}})_{N_l}\)
with \((W_{ef}^{\dagger})_{S_l}\).
Because
\[
(W_{ab}^{\dagger}\otimes I)|\Phi_{ab}\rangle
=|\Phi_3\rangle,
\]
the same calculation applies.
Because each decoder acts only on the retained shares, we may trace out
$A$ and the unavailable shares before applying it.
Every larger authorized subset contains a minimal
one and can recover by discarding the additional shares.

\begin{remark}[Subsets missing an entire pair]
The construction also makes every subset missing
an entire signal--noise pair forbidden.
Indeed, tracing out such a pair in
Eq.~\eqref{eq:app-qutrit-encoded-state} gives
\[
\operatorname{Tr}_{S_lN_l}
\left(\ket{\Phi_{ab}}\!\bra{\Phi_{a'b'}}\right)
=
\delta_{a,a'}\delta_{b,b'}.
\]
Only diagonal branches remain. Tracing out the input
register then removes all dependence on \(\rho_A\),
because
\[
\operatorname{Tr}
\left(W_{ab}\rho_AW_{ab}^{\dagger}\right)=1.
\]
Any further partial trace preserves this input
independence.
\end{remark}

Together, these unitarity, secrecy, and recovery arguments
prove Theorem~\ref{thm:qutrit-construction}.

\section{Alternative Encoding and Decoding Circuits}
\label{app:alt-circuits}

This appendix presents an alternative pair-round implementation of the $\mathbb{F}_4$ encoding and decoding channels established in Theorems~\ref{thm:linear-size-encoding} and~\ref{thm:linear-size-decoding}.
The alternative circuits realize the exact same ideal encoding unitary $U_{M_n}$ and decoding channel $\mathcal{D}_B$, while replacing linear chains of CX gates on the input register $A$ and output register $S_i$ with logarithmic-depth pair-round additions and reducing the total CX gate counts.

\subsection{Pair-Round Encoding Circuit}
\label{app:alt-f4-enc}

\begin{figure*}[!htbp]
\centering
\includegraphics[width=\textwidth]{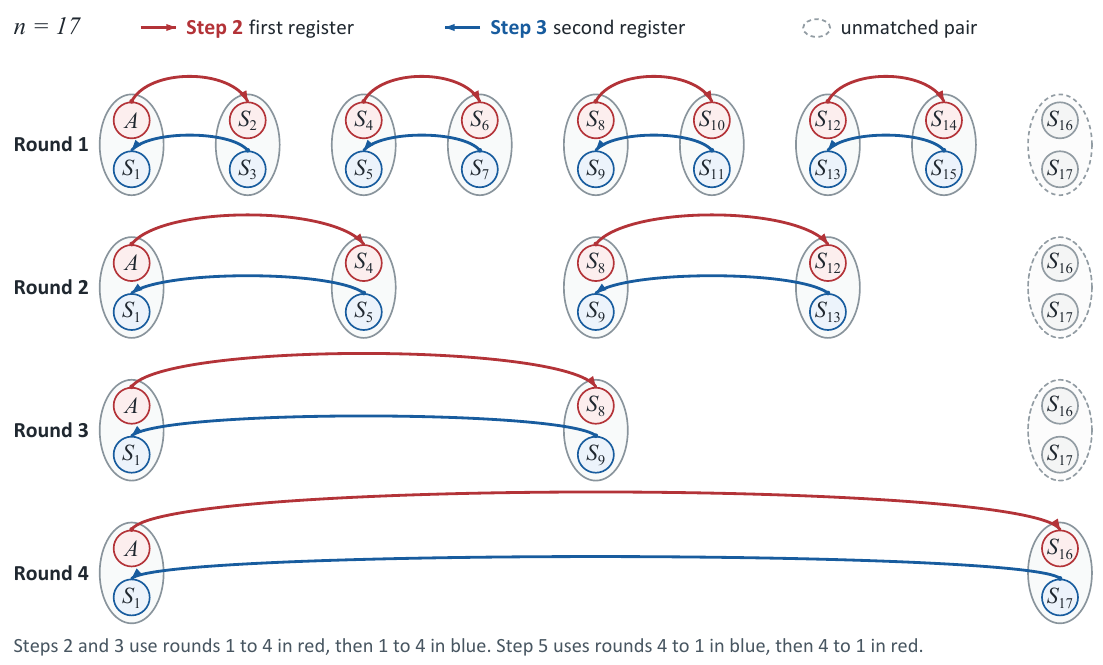}
\caption{Pair-round $\mathbb{F}_4$ encoder for $n=17$ showing upper-register (red) and lower-register (blue) additions across four rounds.}
\label{fig:f4-encoder-pair-rounds}
\end{figure*}

We first illustrate the pair-round encoding circuit for $n=17$, starting from the state
\[
\ket{\psi}_A\bigotimes_{j=1}^{17}\ket{\Phi_4}_{S_jN_j},
\qquad
\ket{\Phi_4}\triangleq\frac{1}{2}\sum_{x\in\mathbb{F}_4}\ket{x,x}.
\]
We prepare each Bell pair by applying a Hadamard gate to each qubit of $S_j$ and a CX gate from that qubit to the corresponding qubit of $N_j$, using $34$ Hadamard gates and $34$ CX gates in total.
The encoding gates act only on $A,S_1,\ldots,S_{17}$.
We track the computational-basis state
\[
\ket{x_0}_A\bigotimes_{j=1}^{17}\ket{x_j}_{S_j},
\qquad
t\triangleq\sum_{i=0}^{17}x_i.
\]
All labels and additions are over $\mathbb{F}_4$, where $\omega^2=1+\omega$.
Figure~\ref{fig:f4-encoder-pair-rounds} shows the nine register pairs, namely $(A,S_1)$ followed by $(S_{2j},S_{2j+1})$ for $1\le j\le 8$.
In Fig.~\ref{fig:f4-encoder-pair-rounds}, ovals enclose register pairs, dashed outlines mark unmatched pairs carried forward to the next round, and each arrow adds its source register label to its target register label.
Steps~2 and~3 traverse rounds~1 through~4 along the red and blue arrows, respectively, whereas Step~5 traverses rounds~4 back to~1 along the blue arrows and then the red arrows.

We implement the encoder in five steps.
\begin{enumerate}
\item We add the first register of each pair to the second.
The state becomes
\[
\ket{x_0,x_0+x_1}_{AS_1}
\bigotimes_{j=1}^{8}\ket{x_{2j},x_{2j}+x_{2j+1}}_{S_{2j}S_{2j+1}}.
\]

\item We list the first register of each pair in order as
$(A,S_2,S_4,S_6,S_8,S_{10},S_{12},S_{14},S_{16})$
and follow the red arrows from round~1 to round~4.
In round~1, the controls $A,S_4,S_8,S_{12}$ and the unmatched register $S_{16}$ form the list for round~2.
After all four rounds, the first registers hold, in their original order,
\[
\begin{aligned}
\bigl(&x_0,\ x_2+x_0,\ x_4+x_0,\ x_6+x_4,\ x_8+x_0,\\
      &x_{10}+x_8,\ x_{12}+x_8,\ x_{14}+x_{12},\ x_{16}+x_0\bigr).
\end{aligned}
\]

\item We start again at round~1 and follow the blue arrows through round~4.
On the register $S_1$, the four additions yield
\[
\begin{aligned}
x_0+x_1
&\xrightarrow{S_3\to S_1}\sum_{i=0}^{3}x_i
 \xrightarrow{S_5\to S_1}\sum_{i=0}^{7}x_i\\
&\xrightarrow{S_9\to S_1}\sum_{i=0}^{15}x_i
 \xrightarrow{S_{17}\to S_1}t.
\end{aligned}
\]
In particular, the register $S_9$ receives $x_{10}+x_{11}$ from $S_{11}$ in round~1 and $\sum_{i=12}^{15}x_i$ from $S_{13}$ in round~2.
It therefore adds $\sum_{i=8}^{15}x_i$ to $S_1$ in round~3.
The pair $(S_{16},S_{17})$ first participates in round~4.

\item We add $\omega$ times the label of $S_1$ to $A$, giving
\[
\ket{x_0,t}_{AS_1}\longmapsto\ket{x_0+\omega t,t}_{AS_1}.
\]

\item We return to Fig.~\ref{fig:f4-encoder-pair-rounds} and first follow the blue arrows through rounds $4,3,2,1$.
Every addition is its own inverse because $u+u=0$ in $\mathbb{F}_4$.
The first gate is again $S_{17}\to S_1$, which adds $x_{16}+x_{17}$ to $t$ and restores $\sum_{i=0}^{15}x_i$ on $S_1$.
After all four blue rounds, the second register of each pair again holds $x_{2j}+x_{2j+1}$ for $0\le j\le 8$.

Next, we follow the red arrows through rounds $4,3,2,1$.
Round~4 again applies $A\to S_{16}$.
Therefore, the updated label on $S_{16}$ becomes
\[
(x_{16}+x_0)+(x_0+\omega t)=x_{16}+\omega t.
\]
Each subsequent red addition cancels the old control label at its target and propagates the same increment $\omega t$.

Finally, we repeat the within-pair additions of Step~1 in reverse order.
The second label in every pair becomes
\[
(x_{2j}+x_{2j+1})+(x_{2j}+\omega t)=x_{2j+1}+\omega t.
\]
\end{enumerate}
The resulting state, including the untouched key registers, is
\[
\ket{x_0+\omega t}_A
\bigotimes_{j=1}^{17}
\bigl(\ket{x_j+\omega t}_{S_j}\ket{x_j}_{N_j}\bigr).
\]
The labels on $A,S_1,\ldots,S_{17}$ agree exactly with the action of $M_{17}=I_{18}+\omega\mathbf{1}_{18}\mathbf{1}_{18}^{\mathsf{T}}$.
By linearity, the circuit implements $U_{M_{17}}$ on arbitrary inputs.
The nine within-pair additions, eight red additions, and eight blue additions each occur twice, at a cost of two CX gates per addition.
Together with the three CX gates of Step~4, the encoder uses $2(9+8+8)\cdot 2+3=103$ CX gates.

\medskip\noindent\emph{Arbitrary $n$.}
We denote the initial labels on $A,S_1,\ldots,S_n$ by $x_0,x_1,\ldots,x_n$ and set $t\triangleq\sum_{j=0}^n x_j$.
Preparing the $n$ signal--noise Bell pairs uses $2n$ Hadamard gates and $2n$ CX gates.
The encoder itself uses $6n+1$ CX gates for odd $n$ and $6n+2$ for even $n$, compared with $6n+4$ in Theorem~\ref{thm:linear-size-encoding}.
Including Bell-pair preparation, the counts are $8n+1$ for odd $n$ and $8n+2$ for even $n$.

In Step~1, we take $(A,S_1)$ as the first pair for odd $n$; for even $n$, we take $(A,S_n)$ as the first pair and set $S_1$ aside.
In both cases, we form the remaining pairs $(S_2,S_3),(S_4,S_5),\ldots$ in order and add the first (upper) register of each pair to the second (lower) register.

In Step~2, we match adjacent pairs from left to right.
Within each match, we add the upper register of the left pair to the upper register of the right pair.
In order to form the list for the next round, we collect these controls in order and append the upper register of the last pair if it was unmatched.
We match consecutive entries of this list in the same way until only $A$ remains.

In Step~3, we start again with the original pairs and reuse the same matches in each round.
Within each match, we add the lower register of the right pair to the lower register of the left pair, carrying the targets and any unmatched last pair forward.
After the final round, the lower register of the first pair holds the sum of all paired input labels.
For $n=1$ and $n=2$, there is only one pair, and thus Step~1 already yields this sum.

In Step~4, for odd $n$, the registers $(A,S_1)$ hold $(x_0,t)$.
We add $\omega$ times the label of $S_1$ to $A$, yielding $(x_0+\omega t,t)$.
For even $n$, the registers $(A,S_n,S_1)$ hold $(x_0,t+x_1,x_1)$ because $S_1$ was set aside.
We add $S_1$ to $A$ and then add $S_n$ to $S_1$, placing $t$ on $S_1$.
Next, we multiply $S_1$ by $\omega^2$, add $S_n$ to $S_1$, and add $S_1$ to $A$ once more.
Because $\omega^2=1+\omega$, the labels on $(A,S_n,S_1)$ become $(x_0+\omega t,t+x_1,x_1+\omega t)$.

In Step~5, we traverse the blue arrows of Step~3 from the last round back to the first, with each arrow directed as drawn.
This restores every lower register, including $S_3,S_5,S_7,\ldots$, to its pair sum from Step~1.
We next traverse the red arrows of Step~2 from the last round back to the first.
Starting from $A$, each control cancels its earlier contribution at its target and propagates the increment $\omega t$, updating every upper signal register $S_2,S_4,\ldots$ to its original label plus $\omega t$.
Finally, we repeat the within-pair additions from upper to lower register, canceling the original upper label from each pair sum and adding $\omega t$ to every lower register.
For even $n$, the unpaired register $S_1$ already received $\omega t$ in Step~4.
Consequently, the register $A$ holds $x_0+\omega t$, each $S_j$ holds $x_j+\omega t$, and each key $N_j$ retains $x_j$.
By linearity, this circuit implements $U_{M_n}$ exactly on arbitrary input states.

\subsection{Pair-Round Decoding Circuit}
\label{app:alt-f4-dec}

We fix a minimal authorized subset $B$ as in Theorem~\ref{thm:linear-size-decoding} and write its ordered register list as
$(S_i, N_i, Q_{j_1}, \ldots, Q_{j_{n-1}})$, where $j_1,\ldots,j_{n-1}$ list the indices other than $i$ and $Q_{j_\ell}\in\{S_{j_\ell},N_{j_\ell}\}$.
We track the computational-basis state
\[
\ket{u}_{S_i}\ket{v}_{N_i}\bigotimes_{\ell=1}^{n-1}\ket{w_\ell}_{Q_{j_\ell}},
\qquad u,v,w_\ell\in\mathbb{F}_4.
\]
We denote by $k$ the number of indices $\ell$ for which $Q_{j_\ell}=S_{j_\ell}$, and as in Theorem~\ref{thm:linear-size-decoding}, we set $\alpha\triangleq\omega^2+k$ and $\beta\triangleq\omega+n-k$.
All arithmetic is over $\mathbb{F}_4$, with integer coefficients reduced modulo two.

First, we jointly update $S_i$ and $N_i$ using four CX gates to map $(u,v)\mapsto(\beta^2 u,v+\beta u)$.
Under the local identification $J$, we denote the two physical qubits of $S_i$ by $(s_1,s_2)$ and those of $N_i$ by $(n_1,n_2)$, with computational-basis bits $(u_1,u_2)$ and $(v_1,v_2)$, respectively.
\begin{itemize}
\item For $\beta=\omega$, we apply $\mathrm{CX}_{s_2\to n_1}$,
$\mathrm{CX}_{s_2\to s_1}$,
$\mathrm{CX}_{s_1\to n_2}$, and
$\mathrm{CX}_{s_1\to s_2}$ in order, mapping $(u_1,u_2,v_1,v_2)\mapsto(u_1+u_2,u_1,v_1+u_2,v_2+u_1+u_2)$, which represents $(\omega^2 u,v+\omega u)$.
\item For $\beta=\omega^2$, we apply $\mathrm{CX}_{s_1\to n_2}$,
$\mathrm{CX}_{s_1\to s_2}$,
$\mathrm{CX}_{s_2\to n_1}$, and
$\mathrm{CX}_{s_2\to s_1}$ in order, mapping $(u_1,u_2,v_1,v_2)\mapsto(u_2,u_1+u_2,v_1+u_1+u_2,v_2+u_1)$, which represents $(\omega u,v+\omega^2 u)$.
\end{itemize}
The state becomes
\[
\ket{\beta^2 u}_{S_i}\ket{v+\beta u}_{N_i}\bigotimes_{\ell=1}^{n-1}\ket{w_\ell}_{Q_{j_\ell}}.
\]
For $n=1$, it remains only to add $(\alpha+1)$ times $N_i$ to $S_i$.
For $n\ge 2$, we first compute the sum of the singleton labels among the $Q_{j_\ell}$.

For odd $n\ge 3$, we pair consecutive singletons starting with $(Q_{j_1},Q_{j_2})$ and apply the first three steps of the pair-round encoder to these pairs.
Specifically, we add the upper (first) register of each pair to its lower (second) register, run the upper-register red rounds, and then run the lower-register blue rounds with the same matches.
After these additions, the register $Q_{j_1}$ retains $w_1$, and the register $Q_{j_2}$ holds $\sum_{\ell=1}^{n-1}w_\ell$.

For even $n\ge 4$, we set $Q_{j_1}$ aside and apply the same procedure to the remaining pairs starting with $(Q_{j_2},Q_{j_3})$.
After the same additions, the register $Q_{j_2}$ holds $w_2$ and the register $Q_{j_3}$ holds $\sum_{\ell=2}^{n-1}w_\ell$.
We then add $Q_{j_1}$ to $Q_{j_2}$ and add $Q_{j_3}$ to $Q_{j_1}$, placing $\sum_{\ell=1}^{n-1}w_\ell$ on $Q_{j_1}$.
For $n=2$, the register $Q_{j_1}$ already holds this sum.

For $n\ge 2$, we next add $S_i$ to $Q_{j_1}$.
Because $S_i$ holds $\beta^2 u$, this gate changes only the label of $Q_{j_1}$.
For odd $n\ge 3$, the state on $(Q_{j_1},Q_{j_2})$ becomes
\[
\ket{w_1+\beta^2 u}_{Q_{j_1}}\left\lvert\sum_{\ell=1}^{n-1}w_\ell\right\rangle_{Q_{j_2}}.
\]
For even $n$, the register $Q_{j_1}$ itself holds the sum, and thus its label becomes $\sum_{\ell=1}^{n-1}w_\ell+\beta^2 u$.

Next, we add $(\alpha+1)$ times the current label of $N_i$ to $S_i$, yielding
\[
\ket{\beta^2 u+(\alpha+1)(v+\beta u)}_{S_i}\ket{v+\beta u}_{N_i}.
\]
Finally, we add $Q_{j_1}$ to $S_i$ for even $n$, or $Q_{j_2}$ to $S_i$ for odd $n\ge 3$.
In either case, the added label equals $\sum_{\ell=1}^{n-1}(w_\ell+\beta^2 u)$ (and this sum is empty for $n=1$).
The final label on $S_i$ is therefore
\[
\begin{aligned}
&\beta^2 u+(\alpha+1)(v+\beta u)+\sum_{\ell=1}^{n-1}(w_\ell+\beta^2 u)\\
&\quad=\bigl[n\beta^2+(\alpha+1)\beta\bigr]u+(\alpha+1)v+\sum_{\ell=1}^{n-1}w_\ell\\
&\quad=\alpha u+(\alpha+1)v+\sum_{\ell=1}^{n-1}w_\ell.
\end{aligned}
\]
The last equality follows as in Theorem~\ref{thm:linear-size-decoding}, because $\beta=\alpha+1$ and $(\alpha+1)^2=\alpha$ for even $n$, whereas $\beta=\alpha$ and $\alpha^2+(\alpha+1)\alpha=\alpha$ for odd $n$.

We next examine the registers other than $S_i$ and $N_i$.
For odd $n\geq 3$, we apply Step~5 of Appendix~\ref{app:alt-f4-enc} to all
singleton registers after pair-round decoding.
For even $n\geq 4$, we first undo the two additional
controlled additions in reverse order: first $Q_{j_3}\to Q_{j_1}$ and then $Q_{j_1}\to Q_{j_2}$.
The labels of $Q_{j_1}$ and $Q_{j_2}$ then become
$w_1+\beta^2u$ and $w_2+\beta^2u$, respectively.
We then apply Step~5 to the remaining registers
$Q_{j_2},\ldots,Q_{j_{n-1}}$.
For $n=1,2$, no further operations are needed.
In all cases, each $Q_{j_\ell}$ holds $w_\ell+\beta^2u$,
exactly as in the linear decoder.
Because the two decoders already yield the same labels on
$S_i$ and $N_i$, there exists a unitary $U_{\mathrm{loc}}$
acting only on the singleton registers such that
\[
I_{S_iN_i}\otimes U_{\mathrm{loc}}
=U_B\widetilde{U}_B^\dagger.
\]
The complete output of the pair-round decoder is therefore
\[
\begin{aligned}
&\widetilde{U}_B
\left(
\ket{u}_{S_i}\ket{v}_{N_i}
\bigotimes_{\ell=1}^{n-1}\ket{w_\ell}_{Q_{j_\ell}}
\right)\\
&\quad =
\left|\alpha u+(\alpha+1)v+
\sum_{\ell=1}^{n-1}w_\ell\right\rangle_{S_i}
\ket{v+\beta u}_{N_i}\\
&\qquad\otimes U_{\mathrm{loc}}^\dagger
\left(
\bigotimes_{\ell=1}^{n-1}
\ket{w_\ell+\beta^2u}_{Q_{j_\ell}}
\right),
\end{aligned}
\]
with the singleton factor omitted for $n=1$.

Moreover, because $\widetilde{U}_B=(I_{S_iN_i}\otimes U_{\mathrm{loc}}^\dagger)U_B$, cyclicity of the partial trace over $B\setminus\{S_i\}$ yields
\[
\widetilde{\mathcal{D}}_B(\sigma_B)=\operatorname{Tr}_{B\setminus\{S_i\}}\bigl((I_{S_iN_i}\otimes U_{\mathrm{loc}}^\dagger)U_B\sigma_B U_B^\dagger(I_{S_iN_i}\otimes U_{\mathrm{loc}})\bigr)=\mathcal{D}_B(\sigma_B)
\]
for every density operator $\sigma_B$ on $B$, and in particular on every encoded state $\mathcal{N}_B(\rho_A)$, recovering $\rho_{S_i}\otimes I_{B\setminus\{S_i\}}/4^n$ before the partial trace by Proposition~\ref{prop:exact-recovery}.

\medskip\noindent\emph{CX gate counts.}
The pair-round decoder uses only CX gates, with two CX gates per ordinary $\mathbb{F}_4$ addition.
First, the joint update of $(S_i,N_i)$ uses four CX gates.
For odd $n\ge 3$, we form $(n-1)/2$ pairs from the $n-1$ singleton registers.
Adding within each pair uses $n-1$ CX gates.
In round~1 of the upper-register additions, there are $\lfloor(n-1)/4\rfloor$ matches using $2\lfloor(n-1)/4\rfloor$ CX gates.
We retain the first pair of each match and any unmatched last pair.
Thus, each round halves the number of pairs (rounding up), and summing the upper rounds yields
\[
\underbrace{2\left\lfloor\frac{n-1}{4}\right\rfloor}_{\text{round 1}}
+\underbrace{2\left\lfloor\frac{n+1}{8}\right\rfloor}_{\text{round 2}}
+\cdots
=2\left(\frac{n-1}{2}-1\right)=n-3
\]
CX gates.
The lower-register blue rounds use the same matches in the opposite direction and therefore also use $n-3$ CX gates, giving $(n-1)+2(n-3)=3n-7$ CX gates to form the sum in $Q_{j_2}$.

For even $n\ge 4$, setting $Q_{j_1}$ aside leaves $(n-2)/2$ pairs.
Within-pair additions use $n-2$ CX gates, each of the upper and lower round sequences uses $n-4$ CX gates, and the final two additions ($Q_{j_1}\to Q_{j_2}$ and $Q_{j_3}\to Q_{j_1}$) use four CX gates, giving $(n-2)+2(n-4)+4=3n-6$ CX gates.
For $n=2$, the register $Q_{j_1}$ already holds the sum.
Therefore, this computation uses zero CX gates.

For $n\ge 2$, adding $S_i$ to $Q_{j_1}$ uses two CX gates, adding $(\alpha+1)$ times $N_i$ to $S_i$ uses three CX gates, and adding the sum register ($Q_{j_2}$ for odd $n\ge 3$, or $Q_{j_1}$ for even $n$) to $S_i$ uses two CX gates.
In both parities, exactly $4+2+3+2=11$ CX gates act on $S_i$ (compared with $4n+5$ in the linear decoder).
Altogether, the pair-round decoder uses $3n+4$ CX gates for odd $n\ge 3$, $3n+5$ CX gates for even $n\ge 2$, and $7$ CX gates for $n=1$.
Including Bell-pair preparation and the pair-round encoder, the end-to-end circuit uses $11n+5$ CX gates for odd $n\ge 3$, $11n+7$ CX gates for even $n\ge 2$, and $16$ CX gates for $n=1$.

\begin{remark}[Relation between the decoding matrices]
For $B_1$ and $n\geq 2$, the controlled additions in
$U_{\mathrm{loc}}^\dagger$ induce an invertible linear
transformation $T$ over $\mathbb{F}_4$ on the labels of
$N_2,\ldots,N_n$. That is,
\[
U_{\mathrm{loc}}^\dagger\ket{\mathbf{x}}
=\ket{T\mathbf{x}},
\qquad \mathbf{x}\in\mathbb{F}_4^{n-1}.
\]
Because the pair-round and linear decoding unitaries satisfy
\[
\widetilde{U}_{B_1}
=(I_{S_1N_1}\otimes U_{\mathrm{loc}}^\dagger)U_{B_1},
\]
their corresponding decoding matrices satisfy
\[
\widetilde{L}_{n,0}=(I_2\oplus T)L_{n,0},
\]
where $I_2$ acts on the coordinates of $(S_1,N_1)$.
\end{remark}

\subsection{Numerical Validation and Gate-Noise Comparison}
\label{app:alt-validation}

We validate the pair-round encoder and decoder in Qiskit and Qiskit Aer under the stabilizer simulator.
First, Table~\ref{tab:pair-round-ideal} summarizes ideal noiseless recovery tests across all $321$ minimal authorized subsets for $n=1,\ldots,6$, together with the subset $B_1$ for $n=17$ and $n=50$.
All $323$ tests attain $F_e=1$, confirming exact recovery across odd and even $n$ and arbitrary counts $k$ of singleton signal blocks.

\begin{table}[!htbp]
\centering
\caption{Ideal noiseless recovery validation of the pair-round circuits across $323$ minimal authorized subsets.}
\label{tab:pair-round-ideal}
\begin{tabular}{cccc}
\toprule
$n$ & Authorized subsets tested & Minimum $F_e$ & Coverage \\
\midrule
1  &   1 & 1 & All minimal \\
2  &   4 & 1 & All minimal \\
3  &  12 & 1 & All minimal \\
4  &  32 & 1 & All minimal \\
5  &  80 & 1 & All minimal \\
6  & 192 & 1 & All minimal \\
17 &   1 & 1 & $B_1$ only \\
50 &   1 & 1 & $B_1$ only \\
\bottomrule
\end{tabular}
\end{table}

\begin{figure*}[!htbp]
\centering
\includegraphics[width=0.96\textwidth]{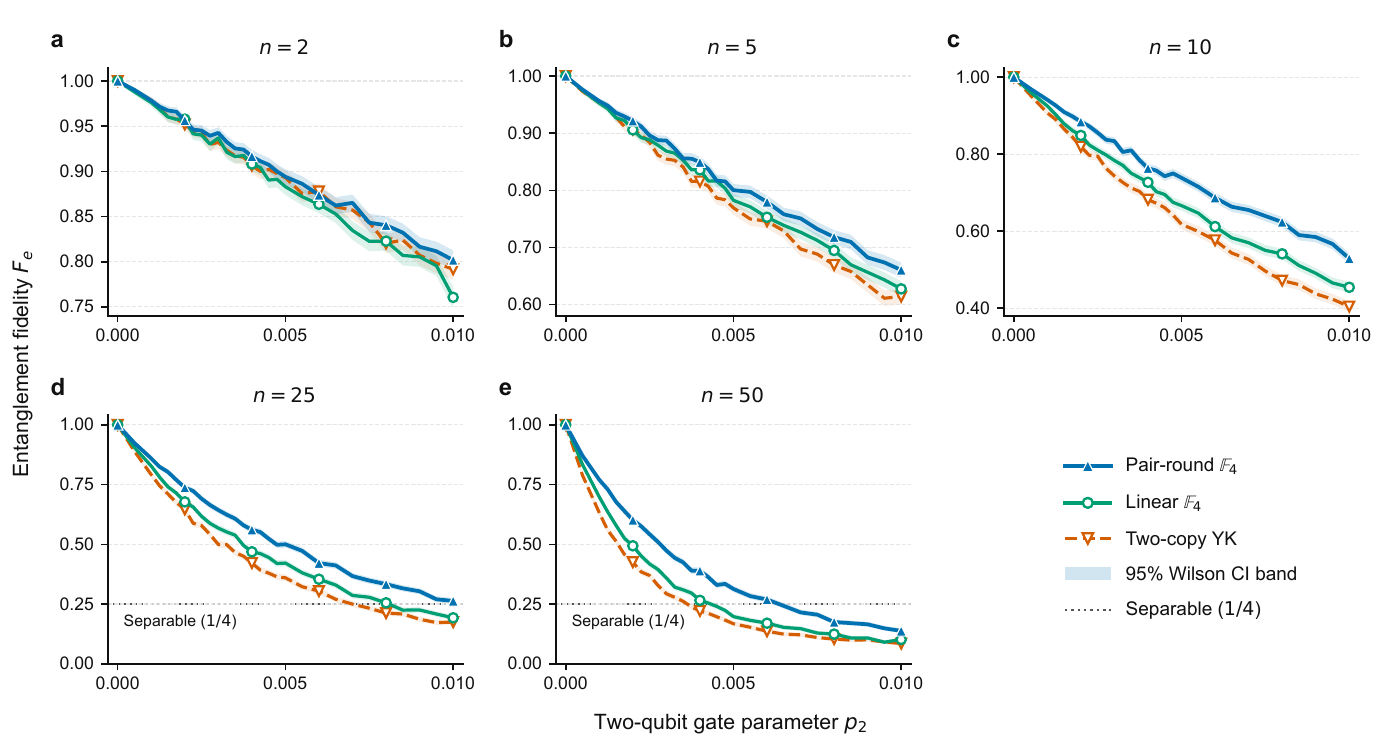}
\caption{Gate-depolarization fidelity $F_e$ on $B_1$ comparing linear $\mathbb{F}_4$, pair-round $\mathbb{F}_4$, and two-copy YK circuits.}
\label{fig:f4-pair-round-gate}
\end{figure*}

Next, we compare the pair-round $\mathbb{F}_4$ circuit, the linear $\mathbb{F}_4$ circuit of Theorems~\ref{thm:linear-size-encoding} and~\ref{thm:linear-size-decoding}, and the two-copy YK baseline on $B_1$ under the gate-depolarization model of Section~\ref{sec:qiskit-validation} ($p_1=p_2/10$, $5000$ shots per point, pointwise 95\% Wilson confidence intervals).
Figures~\ref{fig:f4-pair-round-gate}a--e plot $F_e$ over $p_2\in[0,0.010]$ for $n\in\{2,5,10,25,50\}$, and Table~\ref{tab:pair-round-gate-summary} reports representative values at $p_2\in\{0.002,0.005,0.010,0.020\}$.
The pair-round circuit achieves the highest simulated $F_e$ in $19$ of the $20$ entries of Table~\ref{tab:pair-round-gate-summary}, including $n=2$ at $p_2\ge 0.005$ (where it uses $29$ total CX gates versus $30$ for two-copy YK and $33$ for linear $\mathbb{F}_4$).
In the remaining entry ($n=2$, $p_2=0.002$), the pair-round estimate ($0.9564$) and the linear $\mathbb{F}_4$ estimate ($0.9578$) agree within their $95\%$ Wilson confidence intervals ($[0.9504,0.9617]$ and $[0.9519,0.9630]$, respectively).
At $n=50$, the gain is especially pronounced in the practically relevant low-noise regime: at $p_2=0.002$, the pair-round fidelity is $0.6016$ versus $0.4938$ for linear $\mathbb{F}_4$ and $0.4254$ for two-copy YK; at $p_2=0.005$, the pair-round fidelity remains at $0.3130$ (above the separable bound $F_e=1/4$), whereas linear $\mathbb{F}_4$ at $0.1972$ and two-copy YK at $0.1674$ have both fallen below $1/4$.

\begin{table}[!htbp]
\centering
\caption{Simulated entanglement fidelity $F_e$ on $B_1$ under gate depolarization ($5000$ shots, $p_1=p_2/10$; row maxima in bold).}
\label{tab:pair-round-gate-summary}
\begin{tabular}{ccccc}
\toprule
$n$ & $p_2$ & Linear $\mathbb{F}_4$ & Pair-round $\mathbb{F}_4$ & Two-copy YK \\
\midrule
2 & 0.002 & $\mathbf{0.9578}$ & $0.9564$ & $0.9520$ \\
2 & 0.005 & $0.8830$ & $\mathbf{0.8940}$ & $0.8930$ \\
2 & 0.010 & $0.7606$ & $\mathbf{0.8018}$ & $0.7916$ \\
2 & 0.020 & $0.6192$ & $\mathbf{0.6554}$ & $0.6298$ \\
\midrule
5 & 0.002 & $0.9058$ & $\mathbf{0.9216}$ & $0.9064$ \\
5 & 0.005 & $0.7824$ & $\mathbf{0.8002}$ & $0.7692$ \\
5 & 0.010 & $0.6274$ & $\mathbf{0.6604}$ & $0.6140$ \\
5 & 0.020 & $0.4092$ & $\mathbf{0.4454}$ & $0.3956$ \\
\midrule
10 & 0.002 & $0.8486$ & $\mathbf{0.8842}$ & $0.8192$ \\
10 & 0.005 & $0.6664$ & $\mathbf{0.7386}$ & $0.6180$ \\
10 & 0.010 & $0.4544$ & $\mathbf{0.5292}$ & $0.4044$ \\
10 & 0.020 & $0.2256$ & $\mathbf{0.3122}$ & $0.2056$ \\
\midrule
25 & 0.002 & $0.6776$ & $\mathbf{0.7374}$ & $0.6464$ \\
25 & 0.005 & $0.4214$ & $\mathbf{0.5000}$ & $0.3598$ \\
25 & 0.010 & $0.1924$ & $\mathbf{0.2630}$ & $0.1744$ \\
25 & 0.020 & $0.0944$ & $\mathbf{0.1172}$ & $0.0790$ \\
\midrule
50 & 0.002 & $0.4938$ & $\mathbf{0.6016}$ & $0.4254$ \\
50 & 0.005 & $0.1972$ & $\mathbf{0.3130}$ & $0.1674$ \\
50 & 0.010 & $0.1016$ & $\mathbf{0.1376}$ & $0.0846$ \\
50 & 0.020 & $0.0626$ & $\mathbf{0.0722}$ & $0.0640$ \\
\bottomrule
\end{tabular}
\end{table}

\begin{figure*}[!htbp]
\centering
\includegraphics[width=0.96\textwidth]{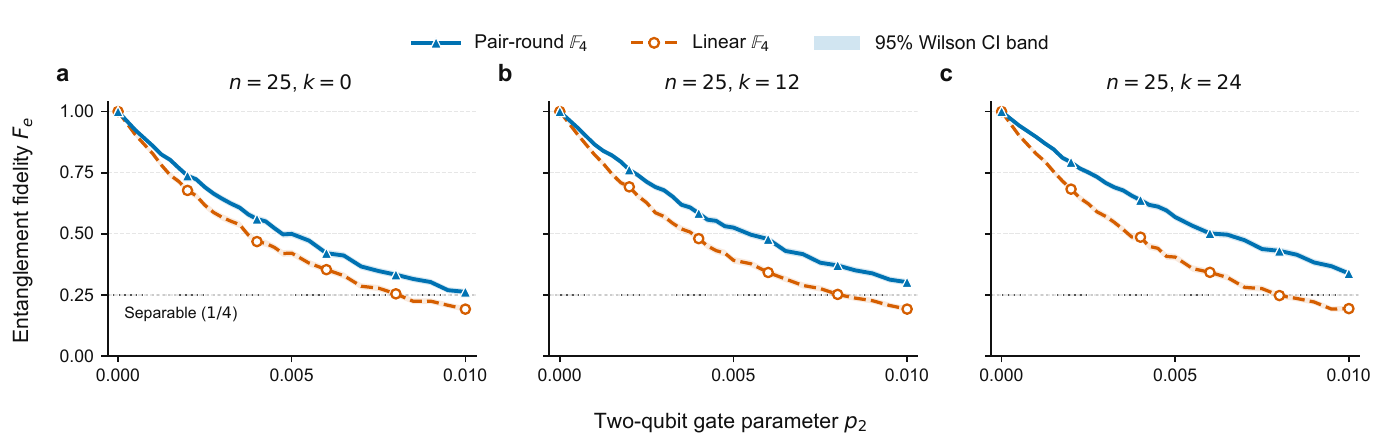}
\caption{Gate-depolarization fidelity $F_e$ at $n=25$ for minimal authorized subsets with $k=0$, $12$, and $24$ singleton signal blocks.}
\label{fig:f4-pair-round-subsets}
\end{figure*}

Finally, in order to check sensitivity to the choice of minimal authorized subset ($k=0$ versus $k>0$), Figs.~\ref{fig:f4-pair-round-subsets}a--c compare the linear and pair-round $\mathbb{F}_4$ circuits at $n=25$ for $k=0$, $k=12$, and $k=24$. For each $k$, both decoders use the ordered register list
$(S_1,N_1,Q_2,\ldots,Q_{25})$, where $Q_j=S_j$
for $j\leq k+1$ and $Q_j=N_j$ otherwise. In the ideal scheme, any minimal authorized subset with the same \(k\) can be brought into this form by permuting the signal--noise pairs.
Whereas the linear $\mathbb{F}_4$ circuit shows nearly flat fidelity across $k$ (at $p_2=0.005$, $F_e=0.4214$, $0.3920$, and $0.4052$ for $k=0,12,24$, respectively), the pair-round circuit improves monotonically with $k$, rising from $0.5000$ at $k=0$ to $0.5258$ at $k=12$ and $0.5686$ at $k=24$ (and similarly from $0.2630$ to $0.3026$ and $0.3382$ at $p_2=0.010$).
This gain arises because correlated errors broadcast to adjacent signal blocks during the final rounds of the pair-round encoder cancel modulo two when those blocks are summed in pairs during decoding.
Consequently, among the three minimal authorized subsets
in Figs.~\ref{fig:f4-pair-round-subsets}a--c, the subset $B_1$ with $k=0$ provides the most conservative
benchmark for the pair-round circuit.

%% file: Acknowledgement.tex
\section*{Acknowledgment}
Yingxian Hui, under the supervision of Yuwen Huang, formulated the problem, established the analytical framework, carried out the mathematical derivations and proofs, and executed the Qiskit simulations, and both authors designed the circuits and wrote the manuscript.
OpenAI GPT was used to assist with developing and cross-checking the proof of Lemma~\ref{lem:qss-parity} and with initial manuscript drafting.
Google Gemini was used to assist with English polishing, style verification, and LaTeX typesetting across the manuscript.
The authors independently verified every mathematical derivation, proof, and numerical result and take full responsibility for the originality, validity, and mathematical correctness of this paper.